\documentclass[11pt,a4paper]{article}
\usepackage{jheppub}
\makeatletter
\gdef\@fpheader{}
\makeatother
\usepackage{amsmath,amssymb,amsthm,bm}
\usepackage{booktabs}
\usepackage{tikz}
\usetikzlibrary{arrows.meta}
\hypersetup{colorlinks=true,linkcolor=blue,citecolor=blue,urlcolor=blue}
\allowdisplaybreaks[2]
\newcommand{\ang}[2]{\langle #1\,#2\rangle}
\newcommand{\sq}[2]{[#1\,#2]}
\newcommand{\sand}[3]{\langle #1|#2|#3]}
\newcommand{\Res}{\operatorname{Res}}
\newcommand{\cut}[2]{\left.#1\right|_{#2}}
\newtheorem{proposition}{Proposition}
\numberwithin{equation}{section}
\preprint{UMN-TH-4608/26}
\title{Spurious-Pole-Free Amplitude\\Reconstruction from Factorization}
\author{Zong-En Chen,}
\author{Zhen Liu,}
\author{and Ishmam Mahbub}
\affiliation{School of Physics and Astronomy, University of Minnesota, Minneapolis, MN 55455, USA}

\emailAdd{chen9613@umn.edu, zliuphys@umn.edu, mahbu008@umn.edu}

\date{}
\abstract{We present an ordered algorithm for reconstructing spurious-pole-free representations of massless and massive tree amplitudes of arbitrary multiplicity directly from lower-point factorization data. At each step, a local term supplies the residue still missing on one physical cut and preserves the residues fixed at earlier steps. The matching uses unshifted kinematics. For the amplitudes studied here, constructibility under a suitable deformation establishes that the sum is complete. Different reconstruction routes generate equivalent representations. We use this freedom to search for representations whose individual terms have collinear scaling no more singular than that of the full amplitude. In the limits considered, these representations avoid cancellations of excess leading singularities between summands and may improve numerical stability. We illustrate this with several representations of the six-gluon NMHV amplitudes. For minimally coupled massive spin-$3/2$ matter, we obtain a new mixed-helicity five-point photon Compton amplitude. The all-line transverse (ALT) shift establishes completion without requiring its quadratic pole locations, even though none of the six ordered photon BCFW shifts vanishes at infinity. These results demonstrate how freedom in reconstructing amplitudes from factorization can yield representations with physically useful analytic properties.}

\begin{document}
\maketitle

\section{Introduction}

Scattering amplitudes are tightly constrained by their singularities. At a physical pole, an amplitude factorizes into a product of lower-point amplitudes, relating processes of different multiplicity. Together with suitable boundary behavior under a complex momentum deformation, these relations determine constructible tree amplitudes through on-shell recursion such as the BCFW recursion~\cite{Britto:2004ap,Britto:2005fq}. These methods have exposed remarkable simplicity in gauge theory and gravity, yielding compact expressions that are difficult to anticipate from Feynman diagrams.  Yet this simplicity need not make locality manifest, since individual terms can contain spurious poles that cancel only in the sum~\cite{Hodges:2009hk,Dixon:2013uaa}. Near these poles, large contributions must cancel to produce a finite amplitude, which can reduce the accuracy of a finite-precision evaluation. For a massive electron--positron pair and three positive-helicity photons, Ref.~\cite{Christensen:2026massiveQED} showed that near a spurious collinear pole, the expression containing that pole required higher working precision to match the accuracy of the physical-pole-only expression. 

One approach is to write a local $n$-point tree amplitude $A_n$ as a sum of rational terms whose denominators contain only physical factorization poles~\cite{Benincasa:2007xk, Schuster:2008nh, Zhou:2014yaa, Arkani-Hamed:2016rak,Rodina:2016jyz,Rodina:2016mbk}\footnote{A numerator can contain a factor that cancels its denominator, leaving a contact contribution with no kinematic poles. Fixed inverse powers of a mass do not change this property. An independent contact coupling, as can occur in an effective field theory, must be specified as input. Its vertices can then enter higher-point factorization channels.},
\begin{equation}
    A_n = \sum_k \frac{N_k(\{p_j,\varepsilon_j\})}
    {\displaystyle\prod_{i\in\mathcal{P}_k} s_i},
    \label{eq:local-ansatz}
\end{equation}
where $s_i=0$ denotes the physical factorization pole in channel $i$, and $\mathcal{P}_k$ lists the channels that appear in the $k$th term. In this form, the residue at each pole contains only physical poles in other channels, and therefore a term that reproduces the residue in one channel may also contribute to the residues in other channels.

However, such manifest locality alone does not guarantee improved numerical behavior. For the six-gluon split-helicity NMHV amplitude, for instance, BCFW representations can contain spurious poles while exhibiting the expected power behavior term by term in two-particle collinear limits~\cite{Dixon:2013uaa}. Conversely, representations containing only physical poles can require cancellations among terms that diverge more strongly than the full amplitude. In higher-order calculations that require evaluations near soft and collinear limits, such cancellations can be especially consequential for numerical precision~\cite{Bothmann:2024hgq}. Eliminating spurious poles is therefore only one criterion for selecting a useful amplitude representation.

Although the amplitude is fixed, its decomposition into terms with physical poles is not. We present an algorithm that exploits this freedom to search for equivalent representations. The same matching equations apply to massless and massive external states. For a constructible amplitude, one suitable deformation suffices to establish completion as explained in Section~\ref{sec:completion}. Each term has only physical factorization poles by construction. We then test whether any term is more singular than the full amplitude in a collinear limit.  Applying this approach to six-gluon NMHV amplitudes, we obtain representations satisfying both requirements in the two-particle, soft and uniform triple-collinear limits. The reconstructed amplitudes agree with known expressions in the literature~\cite{Mangano:1987xk,Arkani-Hamed:2010wgm}. 

The use of singular structure and cut data to guide the reconstruction of tree and loop amplitudes has precedents~\cite{Cohen:2010mi,Zhou:2014yaa,Bern:1994cg,Cao:2025mlt,Laurentis:2019bjh,DeLaurentis:2022otd,DeLaurentis:2026cqa}, as do representations without spurious poles~\cite{Hodges:2009hk,Arkani-Hamed:2010wgm,Backus:2025orx}. A geometric realization of factorization occurs in biadjoint cubic scalar theory, where on each facet of the kinematic associahedron the canonical form factorizes into a wedge product of lower-point forms~\cite{Arkani-Hamed:2017tmz,Arkani-Hamed:2017mur}. Our input is the product of physical subamplitudes on each cut. Section~\ref{sec:update} relates the successive updates to other reconstruction methods. 

For momentum shifts whose on-shell conditions are quadratic in $z$, our method allows amplitudes to be computed analytically without explicitly substituting solutions containing square roots. This occurs for the recently introduced all-line transverse (ALT) shift used to construct massive amplitudes~\cite{Ema2024,Ema:2024rss}.\footnote{Discussions on applying on-shell methods to massive amplitudes can be found in Refs.~\cite{Cohen:2010mi,Shadmi:2018xan,Bachu:2019ehv,Durieux:2019eor,Durieux:2020gip,Balkin:2021dko,Liu:2022alx,Christensen:2024bdt,Christensen:2024xzs,Ema:2024rss,Christensen:2024nre,Ni:2024yrr,Ni:2025xkg,Croft:2026eio,Ni:2026wiz,Ni:2026mia,Jeong:2026dzt,Trott:2026cjj,Wang:2026qhv,Ke:2026irn,Jeong:2026pwk,Li:2026hdw,Bourjaily:2026nlz,Northey:2026mqy}.} At five points, we construct the mixed-helicity photon Compton amplitude for a minimally coupled spin-$3/2$ particle. This amplitude is constructible under the ALT shift~\cite{Ema:2025qgd}. Ref.~\cite{Das:2026cae} gives mixed-helicity five-point Compton expressions whose spurious poles cancel for matter spin $s\leq1$ in gauge theory. The photon BCFW shifts considered in Section~\ref{sec:massive} do not vanish at infinity.

Section~\ref{sec:method} presents the reconstruction in terms of factorization deficits and protected poles. Section~\ref{sec:nmhv} constructs six-gluon NMHV representations in which every summand has only physical poles, and none is more singular than the amplitude in the adjacent collinear, soft and triple-collinear limits. Section~\ref{sec:routes} shows that other channel orderings give different local representations without this property. Section~\ref{sec:massive} develops the massive amplitude application. Section~\ref{sec:summary} concludes with a summary and outlook. Appendix~\ref{sec:shifts} provides conventions and deformations, Appendix~\ref{app:formal} gives the precise consistency statement and the extraction of retained terms, Appendix~\ref{app:nmhv} contains details and checks of the six-gluon examples, and Appendix~\ref{app:massive} lists the massive factorization data.

\subsection*{Summary of Results}
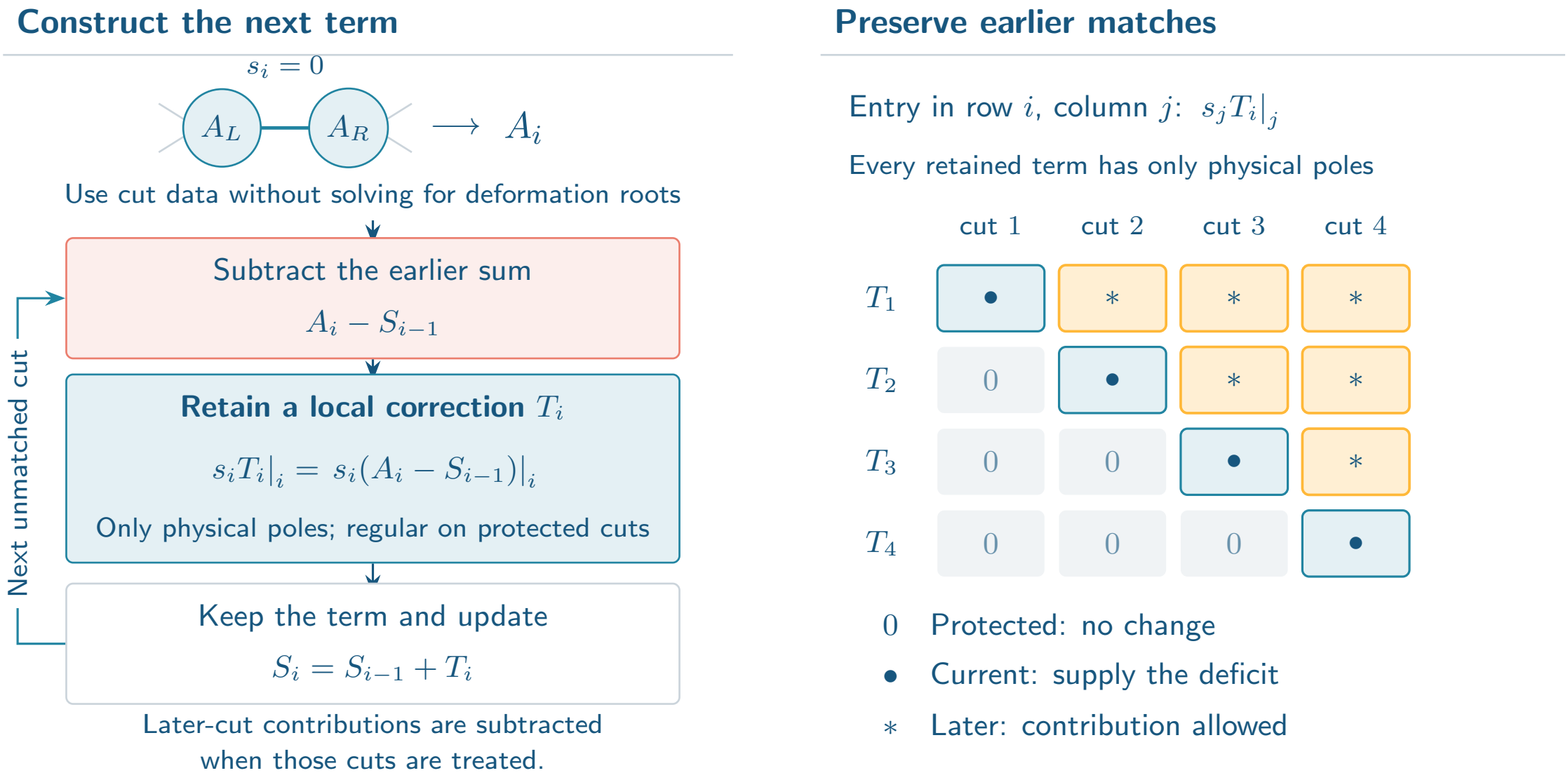
\begin{figure}[!t]
\centering
\begingroup
\definecolor{algInk}{HTML}{17567E}
\definecolor{algTeal}{HTML}{2184A1}
\definecolor{algAmber}{HTML}{FFB838}
\definecolor{algCoral}{HTML}{EB7E6E}
\definecolor{algRule}{HTML}{CBD4DB}
\definecolor{algGrey}{HTML}{F0F3F5}
\colorlet{algMint}{algTeal!12!white}
\colorlet{algSand}{algAmber!22!white}
\colorlet{algRose}{algCoral!13!white}
\resizebox{\linewidth}{!}{%
\begin{tikzpicture}[x=1cm,y=1cm,font=\footnotesize\sffamily,text=algInk,>=Stealth,line width=.55pt,
 algbox/.style={draw=algRule,rounded corners=2pt,fill=white,align=center,inner sep=6pt},
 algarrow/.style={->,draw=algInk,line width=.65pt},
 algsmall/.style={font=\scriptsize\sffamily,align=center}]
\path[use as bounding box] (0,1.02) rectangle (16.35,9.25);
\node[anchor=west,font=\small\sffamily\bfseries] at (.15,8.95) {Construct the next term};
\node[anchor=west,font=\small\sffamily\bfseries] at (8.55,8.95) {Preserve earlier matches};
\draw[algRule] (.15,8.6)--(7.65,8.6);
\draw[algRule] (8.55,8.6)--(16.2,8.6);
\draw[algRule] (1.75,8.1)--(2.15,7.85)--(1.75,7.6);
\draw[algRule] (4.35,8.1)--(3.95,7.85)--(4.35,7.6);
\draw[algTeal,line width=1pt] (2.65,7.85)--(3.45,7.85);
\node[circle,draw=algTeal,fill=algMint,inner sep=3pt] at (2.4,7.85) {$A_L$};
\node[circle,draw=algTeal,fill=algMint,inner sep=3pt] at (3.7,7.85) {$A_R$};
\node[algsmall,above] at (3.05,8.23) {$s_i=0$};
\node at (4.8,7.85) {$\longrightarrow$};
\node[font=\normalsize] at (5.5,7.85) {$A_i$};
\node[algsmall,text=algInk] at (3.95,7.15) {Use cut data without solving for deformation roots};
\draw[algarrow] (3.95,6.9)--(3.95,6.65);
\node[algbox,draw=algCoral,fill=algRose,minimum width=6.3cm,minimum height=.92cm] (subtract) at (3.95,6.1) {Subtract the earlier sum\\[3pt]$A_i-S_{i-1}$};
\draw[algarrow] (subtract.south)--(3.95,5.25);
\node[algbox,draw=algTeal,fill=algMint,minimum width=6.3cm,minimum height=1.7cm] (retain) at (3.95,4.35) {\textbf{Retain a local correction $T_i$}\\[6pt]$\left.s_iT_i\right|_i=\left.s_i(A_i-S_{i-1})\right|_i$\\[5pt]\scriptsize Only physical poles; regular on protected cuts};
\draw[algarrow] (retain.south)--(3.95,3.05);
\node[algbox,minimum width=6.3cm,minimum height=.88cm] (update) at (3.95,2.55) {Keep the term and update\\[3pt]$S_i=S_{i-1}+T_i$};
\draw[algarrow,draw=algTeal] (update.west)--(.3,2.55)--(.3,6.1)--(subtract.west);
\node[algsmall,fill=white,text=algInk,rotate=90,inner sep=3pt] at (.3,4.3) {Next unmatched cut};
\node[algsmall,text width=6.2cm] at (3.95,1.55) {Later-cut contributions are subtracted\\when those cuts are treated.};
\node[anchor=west] at (8.7,8.02) {Entry in row $i$, column $j$: $\left.s_jT_i\right|_j$};
\node[anchor=west,algsmall,text=algInk] at (8.7,7.45) {Every retained term has only physical poles};
\foreach \j in {1,...,4}{
 \node[algsmall] at ({10.3+1.25*(\j-1)},6.85) {cut $\j$};
}
\foreach \i in {1,...,4}{
 \node at (9.18,{6.1-.84*(\i-1)}) {$T_{\i}$};
 \foreach \j in {1,...,4}{
  \ifnum\j<\i
   \fill[algGrey,rounded corners=2pt] ({9.75+1.25*(\j-1)},{5.76-.84*(\i-1)}) rectangle ++(1.1,.68);
   \node[text=algInk!65] at ({10.3+1.25*(\j-1)},{6.1-.84*(\i-1)}) {$0$};
  \else\ifnum\j=\i
   \filldraw[fill=algMint,draw=algTeal,line width=.65pt,rounded corners=2pt] ({9.75+1.25*(\j-1)},{5.76-.84*(\i-1)}) rectangle ++(1.1,.68);
   \node[text=algInk] at ({10.3+1.25*(\j-1)},{6.1-.84*(\i-1)}) {$\bullet$};
  \else
   \filldraw[fill=algSand,draw=algAmber,line width=.75pt,rounded corners=2pt] ({9.75+1.25*(\j-1)},{5.76-.84*(\i-1)}) rectangle ++(1.1,.68);
   \node[text=algInk] at ({10.3+1.25*(\j-1)},{6.1-.84*(\i-1)}) {$\ast$};
  \fi\fi
 }
}
\node[anchor=west] at (9.05,2.72) {$0$\quad Protected: no change};
\node[anchor=west,text=algInk] at (9.05,2.22) {$\bullet$\quad Current: supply the deficit};
\node[anchor=west,text=algInk] at (9.05,1.72) {$\ast$\quad Later: contribution allowed};
\end{tikzpicture}
}
\endgroup
\caption{Reconstructing a tree amplitude one factorization channel at a time. On the selected cut, the product of lower-point amplitudes fixes the residue after summing over internal states. Subtracting the contribution from earlier terms gives the residue that the local term $T_i$ must supply. Each row of the table shows the poles allowed in one term. For example, $T_2$ is regular on cut~1, supplies the missing residue on cut~2, and may contribute to cuts~3 and~4. Each update thus fixes one residue and preserves the residues on all protected cuts. Once all physical cuts are matched, the final sum gives $S_m=A_n$ whenever the theory fixes the remaining pole-free freedom.}
\label{fig:algorithm}
\end{figure}
\textbf{Reconstruction algorithm.} The complete reconstruction algorithm is summarized in Fig.~\ref{fig:algorithm}. We first choose the order in which to match the physical factorization channels. Let $s_I$ denote the propagator denominator in channel $I$. For a massless two-particle channel, we treat the two branches $\langle ij\rangle=0$ and $[ij]=0$ separately. The notation $\left.\cdots\right|_I$ means evaluation at $s_I=0$ on the selected branch. On this cut, the pole coefficient is given by the product of the lower-point amplitudes $A_L$ and $A_R$, summed over internal states.

On the first channel, we construct a term $T_1$ with only physical poles. Its pole coefficient on $s_1=0$ is fixed by factorization,
\begin{equation}
    \left.s_1T_1\right|_1
    =
    \left.\sum_h A_L A_R\right|_1,
\end{equation}
where $h$ labels the internal states. Since $T_1$ can also have a pole in the next channel, it may already supply part of the required pole coefficient there. At step $i$, we subtract the contribution of the earlier terms and match the remaining coefficient,
\begin{equation}
    \left.s_iT_i\right|_i
    =
    \left.\left(\sum_h A_L A_R-s_iS_{i-1}\right)\right|_i,
    \qquad
    S_{i-1}=\sum_{j<i}T_j.
\end{equation}
The new term must contain only physical simple poles and be regular on the channels already treated,
\begin{equation}
    \left.s_jT_i\right|_j=0,\qquad j<i.
\end{equation}
The new term $T_i$ supplies the deficit, so the updated sum matches the current cut and preserves the earlier matches. We repeat this procedure until all factorization conditions are satisfied.

These steps use only factorization data and on-shell identities. Constructibility enters when establishing that their sum is the full amplitude,
\begin{equation}
    A_n=\sum_{i=1}^{m}T_i.
    \label{Eq:sum}
\end{equation}
 Section~\ref{sec:method} gives more details. In practice, it is often unnecessary to work through the whole list of channels, since a single update can satisfy several channel conditions. Different channel orderings can produce different equivalent expressions, and $T_i$ itself can be rewritten using on-shell identities. We use this freedom to search for representations in which no individual rational summand is more singular than the full amplitude in the limits considered.

\textbf{Six-gluon NMHV amplitude.}
For the split-helicity configuration, the reconstruction of Section~\ref{sec:split} gives
\begin{equation}
\begin{aligned}
 A_6(1^-,2^-,3^-,4^+,5^+,6^+)
 ={}&
 -\frac{s_{123}\sand{3}{1+2}{6}^{2}}
 {\sq{1}{2}\sq{2}{3}\ang{3}{4}\ang{4}{5}
  \ang{5}{6}\sq{6}{1}s_{612}}
 \\
 &+\frac{\ang{2}{3}\sq{5}{6}
  \sand{3}{1+2}{6}\sand{1}{5+6}{4}}
 {\sq{2}{3}\ang{3}{4}\ang{5}{6}\sq{6}{1}
  s_{561}s_{612}}
 \\
 &-\frac{\ang{1}{2}\sq{4}{5}\sand{1}{5+6}{4}^{2}}
 {\sq{2}{3}\sq{3}{4}\ang{5}{6}\ang{6}{1}
  s_{561}s_{612}}.
\end{aligned}
\label{eq:six-gluon-local}
\end{equation}
We omit the coupling and a common overall phase. Equation~\eqref{eq:six-gluon-local} reproduces the six-point specialization of Eq.~(70) of Ref.~\cite{Arkani-Hamed:2010wgm} term by term. Each summand (i) has only physical poles and (ii) is no more singular than the full amplitude in the limits considered here. In an adjacent two-particle collinear limit, $\ang{i}{j}$ and $\sq{i}{j}$ scale as $\lambda$. Each two-particle pole in Eq.~\eqref{eq:six-gluon-local} appears as a single bracket, so no summand diverges faster than $\lambda^{-1}$.

Starting instead with the three-particle channels $561$ and $612$ gives another three-term representation of the same amplitude, Eq.~\eqref{eq:splitfinal}, which reproduces the split-helicity case of Eq.~(5.2) of Ref.~\cite{Mangano:1987xk}. In the limits $3\parallel4$ and $6\parallel1$, individual summands grow as $\lambda^{-2}$, and their leading contributions cancel to give the amplitude's $\lambda^{-1}$ behavior. The corresponding alternating- and mixed-helicity representations satisfying both (i) and (ii) are given in Eqs.~\eqref{eq:alt-termwise} and~\eqref{eq:mixed-termwise}, respectively.

\textbf{Higher-point massive amplitudes.}
The algorithm applies to constructible amplitudes without restriction to a particular mass or spin. Using the ALT shift, we obtain the mixed-helicity five-point photon Compton amplitude for minimally coupled spin-$3/2$ matter, given in Eq.~\eqref{eq:p32-5-ppm-result}. Every term contains only physical poles, and the reconstruction avoids explicitly substituting the square-root solutions for the deformation poles. This result demonstrates the method's applicability to massive higher-spin amplitudes.

\section{The reconstruction algorithm}
\label{sec:method}

Section~\ref{sec:update} constructs the amplitude sequentially. Section~\ref{sec:completion} explains why this construction is consistent and when it ends.

Let $A_n$ be the tree amplitude for external on-shell momenta $p_a$, all taken outgoing. A physical channel $I$ specifies a set of external legs and an exchanged particle of mass $M_I$. Its momentum and propagator denominator are
\begin{equation}
 P_I=\sum_{a\in I}p_a,\qquad
 s_I=P_I^2-M_I^2.
 \label{eq:channel}
\end{equation}
The equation $s_I=0$ puts the exchanged particle on shell. We evaluate the factorization data at a generic point of this cut, away from intersections with other poles.

At step $i$, let $s_i$ be the selected propagator denominator and let $\left.\cdots\right|_i$ denote restriction to its cut. For a massless two-particle channel we specify the branch, $+$ for $\langle ab\rangle=0$ or $-$ for $[ab]=0$, as in Eq.~\eqref{eq:branches}. We represent the channel by a rational function $A_i$ that includes its propagator and whose pole coefficient is fixed by factorization,
\begin{equation}
 \cut{s_i A_i}{i}
 =\left.\sum_h A_L A_R\right|_i
 =\cut{s_i A_n}{i}.
 \label{eq:factorization}
\end{equation}
Here $A_L$ and $A_R$ are the lower-point amplitudes on the two sides, and $h$ runs over the allowed internal states. Factorization determines $s_iA_i$ only on the selected cut. Away from the cut, $A_i$ is a chosen rational continuation of these data. Adding any function regular on the selected branch to $A_i$ leaves Eq.~\eqref{eq:factorization} unchanged.  This off-cut freedom is what the reconstruction will exploit.

\subsection{Constructing local corrections from factorization deficits}
\label{sec:update}

Start from $S_0=0$. At step $i$ we add one term $T_i$ to the partial sum,
\begin{equation}
 S_i=S_{i-1}+T_i,\qquad
 S_{i-1}=\sum_{j=1}^{i-1}T_j.
 \label{eq:partialsum}
\end{equation}
We call $T_i$ the \emph{retained term} of step $i$. Once chosen, it is not changed. Following the chosen ordering, step $i$ selects the next channel--branch condition not yet matched by $S_{i-1}$. The retained term must be \emph{local}, meaning that all its poles are simple and lie on allowed physical factorization channels, and it must satisfy
\begin{align}
 \cut{s_iT_i}{i}
 &=\cut{s_i\bigl[A_i-S_{i-1}\bigr]}{i},
 \label{eq:update}\\
 \cut{s_jT_i}{j}&=0,\qquad j<i.
 \label{eq:preservation}
\end{align}
The right-hand side of Eq.~\eqref{eq:update} is the \emph{factorization deficit}, the required pole coefficient minus the contribution already supplied by $S_{i-1}$. The first condition requires $T_i$ to supply this deficit. The second condition preserves the earlier residues. Here $j$ labels an earlier selected channel, and these earlier cuts are \emph{protected}. The updated sum $S_i$ therefore has the required pole coefficient on the current cut and retains all previously protected matches.

A convenient starting expression is $T_i^{\rm raw}=A_i-S_{i-1}$. Terms of $S_{i-1}$ already regular on the current cut may be omitted from this choice. The expression has the correct current coefficient but can contain poles on protected channels. We seek a separation
\begin{equation}
 T_i^{\rm raw}=T_i+E_i,\qquad
 \cut{s_iE_i}{i}=0,
 \label{eq:split-excess}
\end{equation}
where the retained $T_i$ satisfies Eqs.~\eqref{eq:update} and~\eqref{eq:preservation}. The excess $E_i$ has no pole on the current cut, so removing it leaves the current pole coefficient unchanged. However, $E_i$ can carry poles on protected channels, which must be removed from the retained term.  For example, a whole-propagator separation takes the form
\begin{equation}
 T_i^{\rm raw}=\frac{s_jN+s_iM}{s_i\,s_jD}
 =\underbrace{\frac{N}{s_iD}}_{T_i}+\underbrace{\frac{M}{s_jD}}_{E_i},
 \label{eq:extraction-example}
\end{equation}
where $s_j$ is a protected propagator, $N$ and $M$ are polynomials, and $D$ collects the remaining allowed denominator factors and is generically nonzero on the current and protected cuts. The second split-helicity step in Section~\ref{sec:split} does this with the protected product $s_{12}s_{45}$, and Appendix~\ref{sec:extraction} states the general conditions. Alternatively, one can choose an ansatz for $T_i$ whose denominator excludes protected poles and determine its numerator coefficients from the current deficit, as in Sections~\ref{sec:fraction-basis} and~\ref{sec:alternating}. Numerator identities that separate denominator factors and vanishing conditions on numerator ans\"atze are also used in Refs.~\cite{DeLaurentis:2026cqa,DeLaurentis:2022otd}. Here the protected cuts specify which poles the retained correction must avoid.

After each update, compare the new sum with the remaining factorization data. A single term can complete several channels.\footnote{A channel matched in passing can also be protected. If it is left unprotected and a later term changes its residue, it returns to the list of unmatched cuts.\label{fn:protect}} The matching ends as soon as the same partial sum satisfies every required cut identity, including those with zero residue.

The matching equations hold as identities on each selected branch. If the external momenta are deformed, every simple root of $s_i(z)=0$ on that branch therefore gives the required pole coefficient, without any substitution for $z$.\footnote{Ref.~\cite{Cohen:2010mi} similarly verifies a rational one-loop amplitude from its residues and its behavior at infinity without solving for the deformation poles.} A choice of deformation can suggest which channels to visit first. The triangular pattern in Fig.~\ref{fig:algorithm} shows why an earlier match survives each subsequent update.

Finally, the subtraction in Eq.~\eqref{eq:update} follows the approach of Ref.~\cite{Zhou:2014yaa}. In their construction, adding a new channel contribution can spoil an earlier factorization limit. When this happens, they may change the representative of the earlier expression, the new channel expression, or both, so both limits hold. Here, earlier terms remain fixed, and each new term is required to leave the previously matched residues unchanged. In single-flavor massive QED, Christensen and Majestic~\cite{Christensen:2026massiveQED} determine corrections by imposing all channel residues simultaneously at four through six points. Their general procedure then imposes fixed-angle high-energy behavior to determine the contact contributions needed to cancel excess growth. An independent contact term that already obeys the bound requires additional input. They also obtain the amplitudes through nine points by directly sewing lower-point QED amplitudes. 

Ordered unitarity constructions also subtract the contributions of earlier cuts when assembling loop integrands~\cite{Bern:2004cz,Cao:2024olg}. For planar cubic scalar trees, the cut equation reconstructs a surface function by integrating products of lower-point functions in formal propagator variables~\cite{Arkani-Hamed:2024pzc}. Ref.~\cite{Laurentis:2019bjh} reconstructs one-loop coefficients from numerical evaluations, choosing the order of pole removal for stability in selected limits. In our construction, lower-point amplitudes supply the cut data, and each retained term has only physical poles.

\subsection{Why the construction completes}
\label{sec:completion}

After the last update, $S_m$ and $A_n$ have equal residues on every required cut. If these cuts cover all allowed physical poles, including channels with zero target residue, their difference has no kinematic poles. Thus $S_m=A_n$ if the conditions imposed on both expressions fix the pole-free part uniquely. For the amplitudes studied here we establish uniqueness using one suitable on-shell deformation $p_a\mapsto\hat p_a(z)$, with $\hat p_a(0)=p_a$. Along this deformation it suffices to match every possible finite $z$ pole, including those with zero target residue. The difference $A_n(z)-S_m(z)$ is then a polynomial in $z$. If both functions vanish at infinity under this shift, the polynomial vanishes identically. Appendix~\ref{sec:closure} states the precise conditions. A channel independent of the shift, such as $s_{612}$ in the BCFW example, remains an allowed physical denominator.

 The conditions in Eqs.~\eqref{eq:update} and~\eqref{eq:preservation} do not uniquely fix $T_i$. Different choices can have the same residues on the current and earlier cuts but contribute differently to later channels.  When those channels are treated, the subtraction of the partial sum in Eq.~\eqref{eq:update} accounts for these poles automatically, so a change at this step is compensated by later deficits.

To see why an earlier choice of $T_j$ leaves the later matching equations solvable, take all retained terms from a fixed linear space that contains $A_n$. Its elements have the required mass dimension and little-group weights, admit only the allowed physical simple poles, and vanish at infinity under the same deformation. We call these functions \emph{admissible}. Their sum already has the boundary behavior used in the proof.

The remainder $A_n-S_{i-1}$ has exactly the current deficit, because $A_n$ itself reproduces the factorization data. It is also regular on every protected cut, because $S_{i-1}$ already matches $A_n$ there. By linearity, it lies in the same space, so it is an admissible next term. The construction never uses the unknown remainder. Its existence only shows that the next step can be solved.

Each update protects one more channel--branch condition. If the list covers every possible finite pole of the admissible functions, the construction completes after at most as many updates as there are entries. A single update can satisfy several conditions, and a retained term can contain several rational summands. Proposition~\ref{prop:consistency} gives the proof.

With a single required cut, one matching step suffices. The same uniqueness condition fixes any remaining contribution regular on that cut. More generally, given the requisite low-point interactions, constructible amplitudes in Yang--Mills theory, QED, QCD, the electroweak Standard Model and Einstein gravity all admit the same ordered matching procedure~\cite{Cohen:2010mi,Arkani-Hamed:2008bsc}.

\section{Six-gluon NMHV amplitudes with termwise collinear scaling}
\label{sec:nmhv}

This section treats color-ordered six-gluon tree amplitudes in Yang--Mills theory, with the coupling and a common overall phase stripped. Unless stated otherwise, we use the ALT shift of Eq.~\eqref{eq:alt} to establish the boundary behavior. The amplitude's vanishing boundary behavior is established independently in Appendix~\ref{sec:shifts}. In fact, every retained term below is $O(z^{-8})$ under the ALT shift.

An expression with only physical poles can still require cancellations between its summands. A summand with $s_{ij}=-\ang{i}{j}\sq{i}{j}$ in its denominator grows as $1/s_{ij}$ in the real collinear limit $i\parallel j$ if its numerator and remaining denominator factors approach finite nonzero values. The amplitude grows only as $1/\sqrt{s_{ij}}$, so the excess must cancel in the sum. For each six-gluon NMHV helicity configuration we therefore construct a representation in which (i) every summand has only physical poles and (ii) no summand is more singular than the amplitude in the adjacent two-particle collinear, single-soft and uniform adjacent triple-collinear limits. We call property (ii) \emph{termwise collinear scaling}. Here a term means a rational summand, not a retained term $T_i$, which can contain several summands.

Section~\ref{sec:split} obtains the split-helicity representation by extracting retained terms with spinor identities. Section~\ref{sec:fraction-basis} obtains the alternating and mixed representations by coefficient matching in a basis of admissible fractions. Section~\ref{sec:collinear} verifies property (ii) and compares the results with Refs.~\cite{Mangano:1987xk,Arkani-Hamed:2010wgm}. Section~\ref{sec:routes} gives the representations obtained from other channel orderings. Table~\ref{tab:nmhv} summarizes all of them.

We use the product of adjacent invariants $K=s_{12}s_{23}s_{34}s_{45}s_{56}s_{61}$ to organize raw deficits and polynomial corrections. Within each subsection, $T_i,E_i,S_i$ refer to that construction, and the step count starts at $i=1$. Physical labels such as $A_{561}$ and $A_{12}^{-}$ denote channel expressions, whereas $T_1,T_2,\ldots$ denote the terms retained in construction order.

\begin{table}[t]
\centering
\small
\begin{tabular}{@{}llccl@{}}
\toprule
Amplitude & Treated conditions & Summands & Equation & Most singular summand as $i\parallel j$\\
\midrule
Split & $12^-,\,23^-$ & 3 & \eqref{eq:splitfinal-bracket} & $\lambda^{-1}$\\
Alternating & $12^+,\,23^-,\,34^+$ & 6 & \eqref{eq:alt-termwise} & $\lambda^{-1}$\\
Mixed & $34^-,\,45^+,\,45^-$ & 6 & \eqref{eq:mixed-termwise} & $\lambda^{-1}$\\
\midrule
Split & $561,\,612,\,12^-$ & 3 & \eqref{eq:splitfinal} & $\lambda^{-2}$ ($3\parallel4,\,6\parallel1$)\\
Split & $561,\,61^-$ & 3 & \eqref{eq:two-constructions} & $\lambda^{-2}$ ($3\parallel4,\,6\parallel1$)\\
Alternating & $123,\,561,\,612,\,12^+$ & 6 & \eqref{eq:altfinal} & $\lambda^{-2}$ (all six)\\
Mixed & $123,\,561,\,612,\,12^-$ & 6 & \eqref{eq:mixed-final} & $\lambda^{-2}$ ($2\parallel3,\,3\parallel4,\,4\parallel5,\,6\parallel1$)\\
Mixed & $12^-,\,56^+,\,23^+$ & 6 & \eqref{eq:mixed-route2} & $\lambda^{-2}$ ($2\parallel3,\,3\parallel4,\,6\parallel1$)\\
\bottomrule
\end{tabular}
\caption{Different reconstruction routes for the six-gluon NMHV amplitudes. All expressions contain only physical poles. Channels are listed in the order treated, with $+$ and $-$ denoting the angle and square branches. The summand count refers to the individual rational terms, not the number of reconstruction steps. The last column shows the strongest divergence of any term in adjacent two-particle collinear limits, where $\langle ij\rangle,[ij]\sim\lambda$. The first three representations respect the amplitude's $\lambda^{-1}$ scaling term by term. The remaining representations contain $\lambda^{-2}$ terms in the limits listed in parentheses, requiring cancellations in the sum. In the single-soft and uniform triple-collinear limits defined in Section~\ref{sec:collinear}, no summand of any listed representation is more singular than the amplitude. }
\label{tab:nmhv}
\end{table}

\subsection{Split helicity: extracting retained terms}
\label{sec:split}

We write $A_6(---+++)\equiv A_6(1^-,2^-,3^-,4^+,5^+,6^+)$. For the intermediate steps, we use
\begin{equation}
 X \equiv \sand{3}{1+2}{6},\qquad
 Y \equiv \sand{1}{5+6}{4},\qquad
 Z \equiv \sand{5}{1+6}{2}.
 \label{eq:splitxyz}
\end{equation}
Appendix~\ref{app:split-details} collects three identities among $X$, $Y$ and $Z$ that follow from momentum conservation at generic kinematics without imposing any factorization condition (Eqs.~\eqref{eq:xyz1}--\eqref{eq:xyz3}).

We first treat the $\sq{1}{2}=0$ cut. Sewing lower-point amplitudes gives a channel expression $A_{12}^{-}$ with pole coefficient
\begin{equation}
 s_{12}A_{12}^{-}=
 \frac{\ang{1}{2}\ang{2}{3}\ang{1}{6}
 \sq{3}{4}\sq{4}{5}\sq{5}{6}\,s_{123}X^2}
 {s_{23}s_{34}s_{45}s_{56}s_{61}s_{612}}.
 \label{eq:splitdata12}
\end{equation}
We take $T_1=A_{12}^{-}$ as the first retained term. It also matches the pole coefficient on $\ang{4}{5}=0$, so we protect this branch together with $\sq{1}{2}=0$ without a separate update.\footnote{The coefficient on the other branch, $\sq{4}{5}=0$, vanishes because the MHV three-point factor would have two positive-helicity legs. See footnote~\ref{fn:protect} for the option of protecting a branch already matched.}

Next we treat the square branch $\sq{2}{3}=0$. Since $T_1$ contains the factor $\ang{2}{3}/s_{23}=1/\sq{3}{2}$, it already contributes to the pole coefficient on this branch. Subtracting it from the channel expression $A_{23}^{-}$ of Eq.~\eqref{eq:splitalldata} gives the raw correction $T_2^{\rm raw}=A_{23}^{-}-T_1$. Explicitly,
\begin{align}
 T_2^{\rm raw}
 &=\frac{\ang{1}{2}\ang{2}{3}\sq{4}{5}\sq{5}{6}\,s_{123}}
 {K\,s_{561}s_{612}}
 \bigl(s_{612}\ang{3}{4}\sq{1}{6}Y^{2}
 -s_{561}\ang{1}{6}\sq{3}{4}X^{2}\bigr)\nonumber\\
 &=\frac{\ang{1}{2}\ang{2}{3}\sq{4}{5}\sq{5}{6}\,s_{123}Z}
 {K\,s_{561}s_{612}}
 \bigl(s_{561}\ang{1}{2}\sq{4}{5}X
 -s_{612}\ang{2}{3}\sq{5}{6}Y\bigr).
 \label{eq:split2-raw}
\end{align}
The second line follows from Eq.~\eqref{eq:xyz3} multiplied by $s_{612}Y$ minus Eq.~\eqref{eq:xyz1} multiplied by $s_{561}X$. Equation~\eqref{eq:xyz2} writes $s_{123}Z=-\ang{4}{5}\sq{1}{2}Y-\ang{5}{6}\sq{2}{3}X$. In the first term, $\ang{4}{5}\sq{1}{2}$ combines with the prefactor $\ang{1}{2}\sq{4}{5}$ into $s_{12}s_{45}$ and cancels both protected propagators. In the second term, $\ang{5}{6}\sq{2}{3}$ combines with $\ang{2}{3}\sq{5}{6}$ into $s_{23}s_{56}$ and cancels the current propagator. This gives
\begin{align}
 T_2^{\rm raw}&=T_2+E_2,\nonumber\\
 T_2&=-\frac{\ang{2}{3}\sq{5}{6}\,Y
 \bigl(s_{561}\ang{1}{2}\sq{4}{5}X-s_{612}\ang{2}{3}\sq{5}{6}Y\bigr)}
 {s_{23}s_{34}s_{56}s_{61}s_{561}s_{612}},
 \label{eq:split2-T2}\\
 E_2&=-\frac{\ang{1}{2}\sq{4}{5}\,X
 \bigl(s_{561}\ang{1}{2}\sq{4}{5}X-s_{612}\ang{2}{3}\sq{5}{6}Y\bigr)}
 {s_{12}s_{34}s_{45}s_{61}s_{561}s_{612}}.
 \label{eq:split2-E2}
\end{align}
The excess $E_2$ has no $s_{23}$ pole but carries the protected poles $s_{12}$ and $s_{45}$. Dropping it leaves $T_2$, which is regular on both protected branches, as in Eq.~\eqref{eq:extraction-example} with the protected product $s_{12}s_{45}$. The sum $S_2=T_1+T_2$ also matches the remaining channel data of Appendix~\ref{app:split-details}, which provide the closure test. 

The two retained terms simplify further. Cancelling the bracket factors of the adjacent invariants in $T_1$ gives the first term below. Eliminating $Z$ between Eqs.~\eqref{eq:xyz1} and~\eqref{eq:xyz3} in the other way gives
\begin{equation}
 s_{561}\ang{1}{2}\sq{4}{5}X-s_{612}\ang{2}{3}\sq{5}{6}Y
 =\ang{1}{2}\sq{4}{5}\ang{3}{4}\sq{6}{1}Y
 -\ang{2}{3}\sq{5}{6}\ang{6}{1}\sq{3}{4}X.
 \label{eq:split2-identity}
\end{equation}
The left side is the parenthesized factor in Eq.~\eqref{eq:split2-T2}. Each term on the right contains one spinor factor of $s_{34}$ and one of $s_{61}$. Substituting it into $T_2$ cancels these factors term by term, and the completed amplitude is
\begin{equation}
\boxed{
\begin{aligned}
 A_6(---+++)
 ={}&
 -\frac{s_{123}\sand{3}{1+2}{6}^{2}}
 {\sq{1}{2}\sq{2}{3}\ang{3}{4}\ang{4}{5}
 \ang{5}{6}\sq{6}{1}s_{612}}
 \\
 &+\frac{\ang{2}{3}\sq{5}{6}
 \sand{3}{1+2}{6}\sand{1}{5+6}{4}}
 {\sq{2}{3}\ang{3}{4}\ang{5}{6}\sq{6}{1}
 s_{561}s_{612}}
 \\
 &-\frac{\ang{1}{2}\sq{4}{5}\sand{1}{5+6}{4}^{2}}
 {\sq{2}{3}\sq{3}{4}\ang{5}{6}\ang{6}{1}
 s_{561}s_{612}}.
\end{aligned}}
\label{eq:splitfinal-bracket}
\end{equation}
Every two-particle pole in Eq.~\eqref{eq:splitfinal-bracket} appears as a single angle or square bracket. Section~\ref{sec:collinear} shows that no summand is more singular than the amplitude.

\subsection{Alternating and mixed helicity: coefficient matching}
\label{sec:fraction-basis}

For the alternating and mixed configurations, we write each $T_i$ as a linear combination of fractions with only physical poles and constant coefficients, as in Eq.~\eqref{eq:linear-realization}. We keep only fractions that are no more singular than the amplitude in the adjacent two-particle collinear, single-soft and uniform adjacent triple-collinear limits. To determine the coefficients, we add the matching and preservation conditions, Eqs.~\eqref{eq:update} and~\eqref{eq:preservation}, to the linear system one cut at a time. For the representations below, we set any remaining free coefficients to zero.

For the alternating amplitude $A_6(1^-,2^+,3^-,4^+,5^-,6^+)$, treating $\ang{1}{2}=0$, $\sq{2}{3}=0$ and $\ang{3}{4}=0$ gives $T_1+T_2+T_3$, where $T_i$ collects the fractions admitted at the $i$-th step,
\begin{equation}
\boxed{
\begin{aligned}
 T_1={}&\frac{1}{s_{123}s_{561}s_{612}}\biggl(
 \frac{\ang{5}{1}\ang{1}{3}\sq{2}{4}\sq{4}{6}\sand{1}{3+5}{4}^{2}}
 {\ang{1}{2}\sq{3}{4}\sq{4}{5}\ang{6}{1}}
 \\
 &+\frac{\ang{1}{3}^{2}\sq{4}{6}^{2}\sand{3}{5+1}{6}\sand{1}{3+5}{4}}
 {\ang{1}{2}\ang{2}{3}\sq{4}{5}\sq{5}{6}}\biggr),
 \\
 T_2={}&\frac{1}{s_{123}s_{561}s_{612}}\biggl(
 \frac{\ang{5}{1}^{2}\sq{2}{4}^{2}\sand{1}{3+5}{4}\sand{5}{1+3}{2}}
 {\sq{2}{3}\sq{3}{4}\ang{5}{6}\ang{6}{1}}\\
 &+\frac{\ang{3}{5}\ang{5}{1}\sq{2}{4}\sq{6}{2}\sand{5}{1+3}{2}^{2}}
 {\sq{2}{3}\sq{1}{2}\ang{4}{5}\ang{5}{6}}
 \biggr),
 \\
 T_3={}&\frac{1}{s_{123}s_{561}s_{612}}\biggl(
 \frac{\ang{1}{3}\ang{3}{5}\sq{4}{6}\sq{6}{2}\sand{3}{5+1}{6}^{2}}
 {\ang{3}{4}\sq{5}{6}\sq{6}{1}\ang{2}{3}}
 \\
 &+\frac{\ang{3}{5}^{2}\sq{6}{2}^{2}\sand{5}{1+3}{2}\sand{3}{5+1}{6}}
 {\ang{3}{4}\sq{6}{1}\sq{1}{2}\ang{4}{5}}\biggr).
\end{aligned}}
\label{eq:alt-termwise}
\end{equation}
$T_2$ has no $\ang{1}{2}$ pole, and $T_3$ has neither an $\ang{1}{2}$ nor a $\sq{2}{3}$ pole, so each step preserves the branches treated before it.

For the mixed amplitude $A_6(1^-,2^-,3^+,4^-,5^+,6^+)$, treating $\sq{3}{4}=0$, $\ang{4}{5}=0$ and $\sq{4}{5}=0$ gives $T_1+T_2+T_3$, with $T_i$ again the fractions admitted at the $i$-th step,
\begin{equation}
\boxed{
\begin{aligned}
 T_1={}&-\frac{\ang{1}{2}\sq{3}{5}^{2}\sand{1}{5+6}{3}^{2}}
 {\sq{3}{4}\sq{2}{3}\sq{4}{5}\ang{5}{6}\ang{6}{1}s_{561}s_{612}},
 \\
 T_2={}&\frac{1}{s_{561}s_{612}}\biggl(
 \frac{\ang{1}{2}\ang{2}{4}\sq{5}{6}\sand{4}{1+2}{3}\sand{4}{1+2}{6}}
 {\ang{4}{5}\sq{1}{2}\ang{2}{3}s_{123}}
 -\frac{\ang{2}{4}^{2}\sq{5}{6}\sand{4}{1+2}{6}^{2}}
 {\ang{4}{5}\sq{1}{2}\ang{2}{3}\ang{3}{4}\sq{6}{1}}
 \\
 &+\frac{\sand{1}{5+6}{3}\sand{4}{1+2}{3}^{2}\sand{4}{1+2}{6}}
 {\ang{4}{5}\sq{1}{2}\sq{2}{3}\ang{5}{6}s_{123}}\biggr),
 \\
 T_3={}&-\frac{1}{s_{123}s_{561}s_{612}}\biggl(
 \frac{\ang{1}{2}\sq{3}{5}\sq{5}{6}\sand{1}{5+6}{3}\sand{4}{1+2}{3}}
 {\sq{4}{5}\sq{2}{3}\ang{5}{6}}
 +\frac{\ang{1}{2}^{2}\ang{2}{4}\sq{3}{5}\sq{5}{6}^{2}}
 {\sq{4}{5}\ang{2}{3}}\biggr).
\end{aligned}}
\label{eq:mixed-termwise}
\end{equation}
$T_2$ has no $\sq{3}{4}$ pole, and $T_3$ has neither a $\sq{3}{4}$ nor an $\ang{4}{5}$ pole, so each step preserves the branches treated before it.

\subsection{Collinear scaling}
\label{sec:collinear}

We parametrize each limit by a small parameter $\lambda$. In a two-particle collinear limit $i\parallel j$, $\ang{i}{j}$ and $\sq{i}{j}$ scale as $\lambda$, and the amplitude grows as $\lambda^{-1}$. In a soft limit, both spinors of the soft leg scale as $\lambda$, and the amplitude grows as $\lambda^{-2}$. In a uniform triple-collinear limit, all brackets among the three legs scale as $\lambda$, and the amplitude grows as $\lambda^{-2}$.

Split helicity is an exception. As $1\parallel2\parallel3$ or $4\parallel5\parallel6$, the leading term vanishes because the remaining four-point amplitude has three equal helicities. Power counting shows that the amplitude and each summand of Eq.~\eqref{eq:splitfinal-bracket} then vanish as $\lambda^{2}$.

Unless suppressed by its numerator, a summand with $1/s_{ij}$ grows as $\lambda^{-2}$ in the limit $i\parallel j$, faster than the amplitude. In Eqs.~\eqref{eq:splitfinal-bracket}, \eqref{eq:alt-termwise} and~\eqref{eq:mixed-termwise}, every two-particle pole is a single angle or square bracket and contributes only $\lambda^{-1}$. Power counting, given in Appendix~\ref{app:nmhv-checks}, shows that no summand grows faster than the amplitude in any of the limits above, including the two suppressed split-helicity limits. This avoids cancellations of excess leading singularities between summands and may improve numerical stability.

Our reconstruction reproduces three known representations term by term. For split helicity, it gives the six-point specialization of Eq.~(70) of Ref.~\cite{Arkani-Hamed:2010wgm}. For alternating helicity, it gives Eq.~(5.4) of Ref.~\cite{Mangano:1987xk}. For mixed helicity, it gives the gluon component of the noncyclic local triangulation described after Eq.~(68) of Ref.~\cite{Arkani-Hamed:2010wgm}, with the suspension point at the vertex $(2356)$. 

\section{Generating equivalent representations}
\label{sec:routes}
In this section, we provide other equally valid local representations without property (ii). Equations~\eqref{eq:splitfinal}, \eqref{eq:altfinal} and~\eqref{eq:mixed-final} reproduce Eq.~(5.2) of Ref.~\cite{Mangano:1987xk} term by term, with the coefficients of its Table~I. Their summands have only physical poles, but some are more singular than the amplitude in two-particle collinear limits. Section~\ref{sec:split-routes} uses a whole-propagator identity to extract the retained term, and Section~\ref{sec:alternating} determines a polynomial numerator for a fixed denominator. Table~\ref{tab:nmhv} summarizes all routes.

\subsection{Split helicity: three-particle channels first}
\label{sec:split-routes}

Treating the three-particle channels $561$ and $612$ first and then the square branch $\sq{1}{2}=0$ gives three retained terms. The first two are the channel expressions $A_{561}$ and $A_{612}$. The raw deficit on $\sq{1}{2}=0$ has a pole at the protected $s_{612}$, and a whole-propagator separation as in Eq.~\eqref{eq:extraction-example} removes it. Appendix~\ref{app:split-routes} gives further details. The three summands below are $T_1,T_2,T_3$ in construction order:
\begin{equation}
\begin{aligned}
 A_6(---+++)=S_3
 ={}&
 \frac{\ang{2}{3}\sq{5}{6}\sand{1}{5+6}{4}^{2}}
 {\sq{2}{3}\ang{5}{6}s_{34}s_{61}s_{561}}
 \\
 &+\frac{\ang{1}{2}\sq{4}{5}\sand{3}{1+2}{6}^{2}}
 {\sq{1}{2}\ang{4}{5}s_{34}s_{61}s_{612}}
 \\
 &-\frac{s_{123}\sand{3}{1+2}{6}\sand{1}{5+6}{4}}
 {\sq{1}{2}\sq{2}{3}\ang{4}{5}\ang{5}{6}s_{34}s_{61}}.
\end{aligned}
\label{eq:splitfinal}
\end{equation}
The remaining channel data, listed in Appendix~\ref{app:split-details}, provide the closure test. Appendix~\ref{app:nmhv-checks} describes the checks and the independent comparison to known expressions.

Treating $561$ and then the square branch $\sq{1}{6}=0$ is a different route, but it gives the same three summands, now in two retained terms, $T_{1,\mathrm{BCFW}}=T_1$ and $T_{2,\mathrm{BCFW}}=T_2+T_3$. Different routes can therefore lead to the same expression. This route is the channel choice of the BCFW shift of Eq.~\eqref{eq:bcfwshift}, whose nonzero finite-pole data come only from these two channels, and its large-$z$ falloff gives the boundary condition.

Every summand of Eq.~\eqref{eq:splitfinal} contains $s_{34}s_{61}$ in its denominator. As $3\parallel4$ or $6\parallel1$ with real momenta, each term therefore grows as $1/s_{34}$ or $1/s_{61}$, while the amplitude grows only as $1/\sqrt{s_{34}}$ or $1/\sqrt{s_{61}}$, and the excess cancels only in the sum.

\subsection{Alternating helicity: a polynomial correction}
\label{sec:alternating}

We write $A_6(-+-+-+)\equiv A_6(1^-,2^+,3^-,4^+,5^-,6^+)$ and introduce
\begin{equation}
 \mathsf{A} \equiv \ang{1}{3}\sq{4}{6}\sand{5}{1+3}{2},\qquad
 \mathsf{B} \equiv  \ang{5}{1}\sq{2}{4}\sand{3}{5+1}{6},\qquad
 \mathsf{C} \equiv  \ang{3}{5}\sq{6}{2}\sand{1}{3+5}{4}.
 \label{eq:alt-blocks}
\end{equation}
The three nonzero three-particle coefficients give
\begin{align}
 T_1&=\frac{\mathsf{A}^2}{s_{123}s_{12}s_{23}s_{45}s_{56}},\quad
 T_2=\frac{\mathsf{B}^2}{s_{561}s_{56}s_{61}s_{23}s_{34}},\quad
 T_3=\frac{\mathsf{C}^2}{s_{612}s_{34}s_{45}s_{61}s_{12}}.\label{eq:altt123}
\end{align}
Here $T_1=A_{123}$, $T_2=A_{561}$ and $T_3=A_{612}$. Each term is regular on the other two three-particle channels, so $S_3=T_1+T_2+T_3$ already matches all three. It generally leaves nonzero two-particle deficits.

The fourth step treats the angle branch $\ang{1}{2}=0$, with the channel data of Eq.~\eqref{eq:alldatatable}. The raw deficit $A_{12}^{+}-T_1-T_3$ has poles at $s_{123}$ and $s_{612}$, which would change the matched three-particle coefficients. We therefore seek $T_4=N_4/K$ with polynomial $N_4$, built from quadratic products of $\mathsf{A}$, $\mathsf{B}$ and $\mathsf{C}$ times the channel invariants, and fix its coefficients by matching the cut data, as detailed in Appendix~\ref{app:checks}. This gives
\begin{equation}
    T_4=\frac{s_{612}\mathsf{A}\mathsf{B}+s_{561}\mathsf{A}\mathsf{C}+s_{123}\mathsf{B}\mathsf{C}}{K}.
    \label{eq:altu4}
\end{equation}

The resulting amplitude is
\begin{equation}
\begin{aligned}
 &A_6(-+-+-+)\\
 ={}&\frac{\ang{1}{3}^2\sq{4}{6}^2\sand{5}{1+3}{2}^2}{s_{12}s_{23}s_{45}s_{56}s_{123}}
 +\frac{\ang{5}{1}^2\sq{2}{4}^2\sand{3}{5+1}{6}^2}{s_{23}s_{34}s_{56}s_{61}s_{561}}
 +\frac{\ang{3}{5}^2\sq{6}{2}^2\sand{1}{3+5}{4}^2}{s_{12}s_{34}s_{45}s_{61}s_{612}}\\
 &+\frac{1}{s_{12}s_{23}s_{34}s_{45}s_{56}s_{61}}
 \Bigl(s_{612}\ang{1}{3}\ang{5}{1}\sq{4}{6}\sq{2}{4}\sand{5}{1+3}{2}\sand{3}{5+1}{6}\\
 &\qquad+s_{561}\ang{1}{3}\ang{3}{5}\sq{4}{6}\sq{6}{2}\sand{5}{1+3}{2}\sand{1}{3+5}{4}\\
 &\qquad+s_{123}\ang{5}{1}\ang{3}{5}\sq{2}{4}\sq{6}{2}\sand{3}{5+1}{6}\sand{1}{3+5}{4}\Bigr)
\end{aligned}
\label{eq:altfinal}
\end{equation}
There are four retained contributions, or six rational summands when the numerator of $T_4$ is expanded as in Eq.~\eqref{eq:altu4}. The final sum is invariant under the cyclic rotation by two legs, which permutes the three terms in each group.

The closure test of Proposition~\ref{prop:closure} involves fifteen channel--branch conditions, listed in Appendix~\ref{app:checks}. The fourth term completes all twelve two-particle branches while preserving the three three-particle matches, so four updates suffice and Proposition~\ref{prop:closure} gives $S_4=A_6$.

In each of the six adjacent two-particle collinear limits $i\parallel i+1$, some summand of Eq.~\eqref{eq:altfinal} has the full invariant $s_{i,i+1}$ in its denominator and a numerator that does not vanish in the limit, so it grows as $\lambda^{-2}$, faster than the amplitude.

\subsection{Mixed helicity: two reconstruction routes}
\label{sec:mixed}

For $A_6(1^-,2^-,3^+,4^-,5^+,6^+)$ we follow two routes. The first route treats the channels $123$, $561$ and $612$, and then the branch $\sq{1}{2}=0$. The fourth term is fixed by coefficient matching as in Section~\ref{sec:alternating}, with the ansatz specified in Appendix~\ref{app:mixed}. The result is
\begin{equation}
\begin{aligned}
 &A_6(1^-,2^-,3^+,4^-,5^+,6^+)=S_4
 \\
 =&\frac{\ang{1}{2}^2\sq{5}{6}^2\,\sand{4}{1+2}{3}^2}{s_{12}s_{23}s_{45}s_{56}s_{123}}
 +\frac{\ang{2}{4}^2\sq{5}{6}^2\,\sand{1}{5+6}{3}^2}{s_{23}s_{34}s_{56}s_{61}s_{561}}
 +\frac{\ang{1}{2}^2\sq{3}{5}^2\,\sand{4}{1+2}{6}^2}{s_{12}s_{34}s_{45}s_{61}s_{612}}
 \\
 &+\frac{1}{s_{12}s_{23}s_{34}s_{45}s_{56}s_{61}}
 \Bigl(s_{612}\ang{1}{2}\ang{2}{4}\sq{5}{6}^2\sand{4}{1+2}{3}\sand{1}{5+6}{3}
 \\
 &\qquad\qquad\qquad\qquad\quad-s_{561}\ang{1}{2}^2\sq{5}{6}\sq{3}{5}\sand{4}{1+2}{3}\sand{4}{1+2}{6}
 \\
 &\qquad\qquad\qquad\qquad\quad-s_{123}\ang{2}{4}\ang{1}{2}\sq{5}{6}\sq{3}{5}\sand{1}{5+6}{3}\sand{4}{1+2}{6}\Bigr)
\end{aligned}
\label{eq:mixed-final}
\end{equation}
The first three fractions are $T_1,T_2,T_3$, and the last term is $T_4$.

The second route treats $\sq{1}{2}=0$, then $\ang{5}{6}=0$, and finally $\ang{2}{3}=0$. It gives
\begin{equation}
\begin{aligned}
 &A_6(1^-,2^-,3^+,4^-,5^+,6^+)\\
 ={}&
 -\frac{\sand{4}{1+2}{3}^{2}\sand{4}{1+2}{6}^{2}}
 {\sq{1}{2}\sq{2}{3}\ang{3}{4}\ang{4}{5}
 \ang{5}{6}\sq{6}{1}s_{123}s_{612}}
 \\
 &-\frac{1}
 {\ang{5}{6}s_{23}s_{34}s_{61}s_{123}s_{561}s_{612}}
 \Bigl(
 s_{123}s_{612}\ang{2}{4}^{2}\sq{5}{6}
 \sand{1}{5+6}{3}^{2}
 \\
 &\qquad
 +s_{561}s_{612}\ang{1}{2}\ang{2}{4}\sq{5}{6}
 \sand{1}{5+6}{3}\sand{4}{1+2}{3}
 \\
 &\qquad
 -s_{123}s_{561}\ang{1}{2}\ang{2}{4}\sq{3}{5}
 \sand{1}{5+6}{3}\sand{4}{1+2}{6}
 \\
 &\qquad
 -s_{561}^{2}\ang{1}{2}^{2}\sq{3}{5}
 \sand{4}{1+2}{3}\sand{4}{1+2}{6}
 \Bigr)
 \\
 &-\frac{\ang{1}{2}^{3}\sq{3}{5}^{2}\sq{5}{6}}
 {\ang{2}{3}\sq{3}{4}\sq{4}{5}\ang{6}{1}s_{123}s_{612}}.
\end{aligned}
\label{eq:mixed-route2}
\end{equation}
The three retained corrections are displayed in construction order. 
The two routes give different local expressions of the same amplitude, with four and three retained updates, respectively, and six rational summands each. Fewer updates therefore need not give fewer summands. Appendix~\ref{app:mixed} specifies the first-route ansatz, outlines the second route, and lists the channel data reproduced by both expressions. Summands of Eq.~\eqref{eq:mixed-final} are more singular than the amplitude as $2\parallel3$, $3\parallel4$, $4\parallel5$ and $6\parallel1$, and summands of Eq.~\eqref{eq:mixed-route2} as $2\parallel3$, $3\parallel4$ and $6\parallel1$.

\section{Massive spin-\texorpdfstring{$3/2$}{3/2} amplitudes with photons}
\label{sec:massive}

We now apply the algorithm to Compton amplitudes of a massive spin-$3/2$ fermion--antifermion pair with two or three photons. After the same-helicity five-point example, we turn to the main application: the mixed-helicity amplitude, for which none of the six ordered photon BCFW shifts vanishes at infinity. We strip the overall electromagnetic coupling, take all momenta outgoing, and give both massive legs a common mass $m$.

\subsection{Three-point inputs and constructibility}

For massive spinors, we follow the covariant massive spinors introduced in Ref.~\cite{Arkani-Hamed:2017jhn}, with bold labels denoting massive legs. We follow the spinor conventions of Ref.~\cite{Ema:2025qgd} and choose all momenta outgoing. Throughout, we will suppress the $SU(2)$ little-group indices of each spin-$3/2$ state. The minimal cubic amplitudes are~\cite{Arkani-Hamed:2017jhn,Chiodaroli:2021eug,Ema:2025qgd}
\begin{equation}
 A_3(\mathbf{a},\bar{\mathbf{b}},k^+)=x_{ab}\frac{\ang{\mathbf{a}}{\mathbf{b}}^3}{m^2},\qquad
 A_3(\mathbf{a},\bar{\mathbf{b}},k^-)=\widetilde x_{ab}\frac{\sq{\mathbf{a}}{\mathbf{b}}^3}{m^2},
 \label{eq:massive-cubic}
\end{equation}
where the x-factor is defined as
\begin{equation}
 x_{ab}=\frac{\sand{\zeta}{p_a}{k}}{m\ang{\zeta}{k}},\qquad
 \widetilde x_{ab}=\frac{[\zeta|p_a|k\rangle}{m\sq{\zeta}{k}}.
 \label{eq:massive-x}
\end{equation}
The three-point amplitudes are independent of the reference spinor $\zeta$ on three-point on-shell kinematics. The sum over internal states in Eq.~\eqref{eq:factorization} contracts the three little-group indices of the two subamplitudes with $\varepsilon_{I_1J_1}\varepsilon_{I_2J_2}\varepsilon_{I_3J_3}$, using $|{-\mathbf{P}}\rangle=|\mathbf{P}\rangle$ and $|{-\mathbf{P}}]=-|\mathbf{P}]$ for the crossed internal leg.

For a massive leg $a$ and photon $i$, the propagator denominator is $s_{ai}=(p_a+p_i)^2-m^2=2p_a\cdot p_i$. We use the ALT shift. For minimal coupling, the four- and five-point Compton amplitudes considered here are constructible under this shift by dimensional analysis and the current constraint~\cite{Ema:2025qgd}.\footnote{See Ref.~\cite{Chiodaroli:2021eug} for a detailed discussion of the current constraint and minimal coupling.} The reconstruction is performed for transverse spin-$3/2$ states, and the results are expressed covariantly in massive spinor-helicity notation.
\subsection{Four-point Compton amplitude}

At four points the massive legs are $\mathbf{1},\bar{\mathbf{2}}$ and the photons are $3,4$. The only propagator poles are $s_{13}$ and $s_{14}$. Starting with the $s_{13}$ channel, one retained term also matches the $s_{14}$ coefficient and completes the same-helicity amplitude:
\begin{equation}
{A_4(\mathbf{1},\bar{\mathbf{2}},3^+,4^+)=\frac{\langle\mathbf{12}\rangle^3[34]^2}{m\,s_{13}s_{14}}}
 \label{eq:p32-4-pp-result}
\end{equation}

For opposite photon helicities, we first match the $s_{13}$ channel and then supply the remaining $s_{14}$ deficit, giving two retained terms:
\begin{equation}
{
\begin{aligned}
 &A_4(\mathbf{1},\bar{\mathbf{2}},3^+,4^-)\\
 =&-\frac{\bigl(\langle\mathbf{1}4\rangle[3\mathbf{2}]+\langle\mathbf{2}4\rangle[3\mathbf{1}]\bigr)^2\langle\mathbf{1}|p_1+p_3|\mathbf{2}]}{m^2s_{13}s_{14}}\\
 +&\frac{\bigl(\langle\mathbf{1}4\rangle[3\mathbf{2}]+\langle\mathbf{2}4\rangle[3\mathbf{1}]\bigr)\langle\mathbf{1}4\rangle[3\mathbf{2}][\mathbf{1}|p_1+p_4|\mathbf{2}\rangle}{m^4s_{14}}
\end{aligned}}
\label{eq:p32-4-pm-result}
\end{equation}
The second term has no $s_{13}$ pole and therefore preserves the matched $s_{13}$ channel. Appendix~\ref{app:massive} gives the sewn coefficients and the extraction of the second term from the raw correction. These results reproduce the four-point amplitudes of Ref.~\cite{Ema:2025qgd} and serve as lower-point inputs for the five-point construction.

\subsection{Five points with equal photon helicities}

For the five-point amplitude, we denote the massive legs as $\mathbf{1},\bar{\mathbf{5}}$ and the photons as $2,3,4$. The six physical channels are $s_{12},s_{13},s_{14},s_{52},s_{53},s_{54}$. Treating the three channels adjacent to leg $5$ gives
\begin{equation}
{
\begin{aligned}
 &A_5(\mathbf{1},2^+,3^+,4^+,\bar{\mathbf{5}})\\
 =&\frac{\langle\mathbf{15}\rangle^3}{m\,s_{12}s_{13}s_{14}}\Bigl(
 \frac{[34]^2[2|p_1p_5|2]}{s_{52}}
 +\frac{[24]^2[3|p_1p_5|3]}{s_{53}}+\frac{[23]^2[4|p_1p_5|4]}{s_{54}}\Bigr)
\end{aligned}}
\label{eq:p32-5-ppp-result}
\end{equation}

The three displayed contributions supply all six factorization coefficients. Each has only physical poles and falls as $z^{-6}$ under the ALT deformation. For equal photon helicities, the spin dependence of a minimally coupled massive pair factors out of the amplitude~\cite{Ochirov:2022nqz}. This is visible term by term at five points. After relabeling, the electron--positron amplitude in Eq.~(2.4) of Ref.~\cite{Christensen:2026massiveQED} has the same three photon numerators and propagator denominators as Eq.~\eqref{eq:p32-5-ppp-result}. With the coupling stripped off, the overall spin factor is $m\langle\mathbf{15}\rangle$ for spin $1/2$ and $\langle\mathbf{15}\rangle^3/m$ for spin $3/2$. At $s=3/2$, Eq.~(4.10) of Ref.~\cite{Das:2026cae} agrees with Eq.~\eqref{eq:p32-5-ppp-result} up to an overall normalization. For mixed photon helicities, the next subsection gives, to our knowledge, the first explicit spurious-pole-free expression for the five-point amplitude with a minimally coupled massive spin-$3/2$ pair.

\subsection{Five points with mixed photon helicities}

For the $2^+3^+4^-$ amplitude, matching the $52$, $53$ and $54$ channels does not complete the reconstruction. We select these channels in this order and then treat $12$. Appendix~\ref{app:massive} gives the sewn pole coefficients.

The channel expressions $A_{52}$, $A_{53}$ and $A_{54}$ are each regular on the other two selected channels, so they could be retained directly in the first three steps. We instead use the identities of Eq.~\eqref{eq:p32-5-red} in Appendix~\ref{app:massive} to separate each raw contribution as $T_i^{\mathrm{raw}}=T_i+E_i$, as in Eq.~\eqref{eq:split-excess}. Each excess $E_i$ is regular on its current cut. Dropping these excesses preserves the three selected matches and gives a shorter fourth correction. The first retained term is

\begin{align}
 T_1&=\frac{m\langle\mathbf{15}\rangle+[\mathbf{1}4]\langle\mathbf{5}4\rangle}{m^2s_{13}s_{14}s_{52}}\Bigl(\frac{\bigl(\langle\mathbf{1}4\rangle[3\mathbf{5}]+\langle\mathbf{5}4\rangle[3\mathbf{1}]\bigr)^2[2|p_1p_5|2]}{s_{12}}
 \nonumber\\
 &\quad-\langle\mathbf{1}4\rangle[32][2\mathbf{5}]\Bigl(2\langle\mathbf{1}4\rangle[3\mathbf{5}]+2\langle\mathbf{5}4\rangle[3\mathbf{1}]+\frac{\langle\mathbf{1}4\rangle[32]\langle2\mathbf{5}\rangle}{m}\Bigr)\Bigr)
 \nonumber\\
 &+\frac{\langle\mathbf{5}4\rangle[3\mathbf{1}]}{m^4s_{13}s_{52}}\Bigl(\frac{\bigl(\langle\mathbf{1}4\rangle[3\mathbf{5}]+\langle\mathbf{5}4\rangle[3\mathbf{1}]\bigr)\langle\mathbf{1}|p_1+p_3|\mathbf{5}][2|p_1p_5|2]}{s_{12}}
 \nonumber\\
 &\quad-[2\mathbf{5}]\bigl(\langle\mathbf{1}4\rangle[3\mathbf{5}]+\langle\mathbf{5}4\rangle[3\mathbf{1}]\bigr)\langle\mathbf{1}|p_1+p_3|2]
 \nonumber\\
 &\quad-[2\mathbf{5}]\langle\mathbf{1}4\rangle[32]\langle\mathbf{1}|p_1+p_3|\mathbf{5}]
 \nonumber\\
 &\quad-\frac{\langle\mathbf{1}4\rangle[32]\langle\mathbf{1}|p_1+p_3|2][2\mathbf{5}]\langle2\mathbf{5}\rangle}{m}\Bigr).
 \label{eq:p32-5-ppm-UE1}
\end{align}
Since $T_1$ has no $s_{53}$ pole, the second retained term is obtained by exchanging the two positive-helicity photons,
\begin{equation}
 T_2=T_1\big|_{2\leftrightarrow3}.
 \label{eq:p32-5-ppm-UE2}
\end{equation}
On $s_{54}=0$, the first two terms are regular, so the raw contribution is $A_{54}$. Applying the second identity of Eq.~\eqref{eq:p32-5-red} and dropping the excess regular on this cut gives a third term that is regular on both protected channels:
\begin{align}
 T_3=\frac{[23]^2}{s_{12}s_{13}s_{54}}\biggl(&\frac{\langle\mathbf{15}\rangle^3\langle4|p_1p_5|4\rangle}{m\,s_{14}}
 \nonumber\\
 -&\frac{\langle\mathbf{1}4\rangle\langle4\mathbf{5}\rangle}{m^3} \Bigl(3m^2\langle\mathbf{15}\rangle^2
 +3m\langle\mathbf{15}\rangle\langle\mathbf{1}4\rangle[4\mathbf{5}]+\langle\mathbf{1}4\rangle^2[4\mathbf{5}]^2\Bigr)\biggr).
 \label{eq:p32-5-ppm-UE3}
\end{align}

After three steps, the channels $s_{52},s_{53},s_{54}$ match, but none of $s_{12},s_{13},s_{14}$ does. We next select $s_{12}=0$ and require the fourth correction to supply its deficit:
\begin{equation}
 \cut{s_{12}T_4}{s_{12}=0}=\cut{s_{12}\bigl(A_{12}-T_1-T_2-T_3\bigr)}{s_{12}=0}.
 \label{eq:p32-5-ppm-cut4}
\end{equation}
To preserve the three matched channels, $T_4$ must be regular at $s_{52}=0$, $s_{53}=0$ and $s_{54}=0$. We seek a representative of the form $T_4=N_4/(s_{12}s_{13}s_{14})$, with polynomial $N_4$. Appendix~\ref{app:massive} derives a numerator that satisfies Eq.~\eqref{eq:p32-5-ppm-cut4}, giving
\begin{equation}
\begin{aligned}
 T_4&=\frac{[23]^2\langle\mathbf{1}4\rangle}{m^3s_{12}s_{13}s_{14}}\Bigl(\bigl(m\langle\mathbf{15}\rangle+[\mathbf{1}4]\langle\mathbf{5}4\rangle\bigr)\langle\mathbf{1}4\rangle\langle\mathbf{5}|p_1|\mathbf{5}]\\
 &\quad+\langle\mathbf{5}4\rangle\langle\mathbf{15}\rangle\bigl(m^2\langle\mathbf{15}\rangle-s_{14}[\mathbf{15}]\bigr)\Bigr)
 \\
 &\quad-\frac{\langle\mathbf{5}4\rangle[2\mathbf{1}][3\mathbf{1}]}{m^3s_{12}s_{13}}\bigl(2\langle\mathbf{1}4\rangle[2\mathbf{5}][3\mathbf{5}]+\langle\mathbf{5}4\rangle([2\mathbf{1}][3\mathbf{5}]+[3\mathbf{1}][2\mathbf{5}])\bigr).
\end{aligned}
\label{eq:p32-5-ppm-U4}
\end{equation}

The four retained terms give
\begin{equation}
    \boxed{A_5(\mathbf{1},2^+,3^+,4^-,\bar{\mathbf{5}})=T_1+T_2+T_3+T_4}
    \label{eq:p32-5-ppm-result}
\end{equation}
Every retained term has only physical simple poles. Their ALT falloffs are $z^{-2}$, $z^{-2}$, $z^{-4}$ and $z^{-4}$, respectively. The completed sum is symmetric under $2\leftrightarrow3$. Although $T_4$ is constructed from the deficit on the $12$ channel, adding it also completes the $13$ and $14$ channels while preserving the three earlier matches.\footnote{We also checked the high-energy behavior at fixed $m$, for physical kinematics in which the center-of-mass energy grows at fixed scattering angles and energy fractions. We used three such configurations for each of the two inequivalent photon crossings. In every helicity component, no retained term grows faster than the full amplitude.}

For the same-helicity five-point amplitude, photon BCFW shifts can have vanishing large-$z$ behavior. For generic kinematics and massive polarizations, none of the six ordered photon BCFW shifts vanishes at infinity in the mixed-helicity case. The shifts $[2,4\rangle$ and $[3,4\rangle$ grow as $z^{4}$, while $[2,3\rangle$, $[3,2\rangle$, $[4,2\rangle$ and $[4,3\rangle$ behave as $z^{0}$. For the transverse configurations and interactions specified above, ALT supplies a deformation with vanishing boundary behavior. The ordered reconstruction then obtains the four explicit local corrections from lower-point data without evaluating the quadratic deformation roots.

This mixed-helicity spin-$3/2$ Compton amplitude is the main massive amplitude result of this paper. Ref.~\cite{Das:2026cae} gives five-point Compton expressions whose spurious poles cancel for matter spin $s\leq1$ in gauge theory and $s\leq2$ in gravity. Spin-$3/2$ coupled to photons lies outside this range.

\section{Summary and outlook}
\label{sec:summary}

In this work, we have presented a method for constructing tree amplitudes with only physical poles in each term. It applies to both massless and massive amplitudes. We illustrate its use by revisiting six-gluon NMHV amplitudes and computing a new five-point photon Compton amplitude for massive spin-$3/2$ matter.

The method works directly with lower-point factorization data. The matching equations do not require a particular momentum shift. As the six-gluon NMHV examples illustrate, different channel orderings and on-shell identities can yield different expressions for the same amplitude. For split helicity, the construction recovers the six-point specialization of Eq.~(70) of Ref.~\cite{Arkani-Hamed:2010wgm} term by term. For alternating helicity, it reproduces Eq.~(5.4) of Ref.~\cite{Mangano:1987xk}. For mixed helicity, it recovers a noncyclic local triangulation of Ref.~\cite{Arkani-Hamed:2010wgm}. In these three representations, the individual rational summands satisfy the scaling criteria of Section~\ref{sec:collinear}.

Higher-multiplicity gluon amplitudes provide a test of how generally ordered reconstruction can yield the correct collinear scaling term by term. The seven-gluon NMHV and eight-gluon $\mathrm{N}^2\mathrm{MHV}$ sectors provide concrete next examples. The update equations apply to any helicity sector. In $\mathcal{N}=4$ super-Yang--Mills theory, the sum over internal states can be written as a Grassmann integral of two lower-point superamplitudes~\cite{Drummond:2008cr}. We would like to see which local representations emerge when this sewing supplies the channel data.

Our reconstruction method allowed us to apply the ALT shift without explicitly solving for its deformation poles, yielding a new mixed-helicity five-point spin-$3/2$ photon Compton amplitude. This result may provide input for studies of the classical root-Kerr limit~\cite{Cangemi:2023ysz}. Extending the calculation to higher-point gravitational Compton amplitudes would be relevant to studies of the classical Kerr limit~\cite{Cangemi:2023bpe}. For the minimal interactions considered in Ref.~\cite{Ema:2025qgd}, these gravitational amplitudes are constructible under the ALT shift at arbitrary multiplicity for matter spin $s\leq5/2$. We plan to compute them using the reconstruction method presented here.

A general algorithm for extracting a representative $T_i$ would allow us to automate the reconstruction, including for massive Standard Model amplitudes. For a fixed denominator and numerator basis, matching the current residue and protecting the earlier cuts give linear constraints on the coefficients. Different solutions and channel orderings provide pairs of equivalent expressions for the same process, often exposing different collinear limits. Such pairs could serve as training data and benchmarks for transforming one physically motivated representation into another using automated simplification methods~\cite{Cheung:2024svk,Shih:2026lmy,Fei:2026gwf}. An extension to loop integrands would require specifying an integrand space, matching a sufficient set of generalized cuts, and controlling any contributions invisible to those cuts.

\section*{Acknowledgments}

We thank Neil Christensen, Lance Dixon, Ting Gao, and Jaroslav Trnka for helpful discussions. We acknowledge assistance from Claude (Anthropic) and OpenAI tools in developing numerical code, carrying out computational checks, and writing. The reconstruction algorithm was conceived and developed by the authors, drawing on experience from their new and previous by-hand calculations, particularly the ALT shift constructive amplitudes; it was not generated by these tools. All scientific judgments and conclusions are those of the authors.

This work was supported in part by the U.S. Department of Energy under grant \mbox{DE-SC0011842} and by a Sloan Research Fellowship from the Alfred P. Sloan Foundation.

\appendix
\addtocontents{toc}{\protect\setcounter{tocdepth}{2}}
\section{Conventions and deformations}
\label{app:supporting}
\label{sec:shifts}

We consider color-ordered Yang--Mills tree amplitudes with all momenta outgoing, stripping the coupling and a common overall phase. For external leg labels $a,b,c$, our conventions are
\begin{equation}
 p_a=|a\rangle[a|,\qquad
 s_I=P_I^2,\qquad s_{ab}=-\ang{a}{b}\sq{a}{b},\qquad
 \sand{a}{P_J}{c}=\sum_{b\in J}\ang{a}{b}\sq{b}{c}.
 \label{eq:conventions}
\end{equation}
We also use the shorthand $\sand{a}{b+c}{d}\equiv\sand{a}{p_b+p_c}{d}$. The MHV and parity-conjugate lower-point amplitudes are normalized by
\begin{equation}
 A_n^{\rm MHV}(r^-,s^-)
 =\frac{\ang{r}{s}^{4}}
 {\ang{1}{2}\ang{2}{3}\cdots\ang{n}{1}},
 \label{eq:pt}
\end{equation}
with internal momenta crossed according to the all-outgoing convention described below~\cite{Parke:1986gb}. At six points, external labels are understood modulo six, so the last adjacent pair is $(6,1)$. We use the adjacent two-particle invariants and the three independent three-particle invariants $s_{123},s_{561},s_{612}$. The six-gluon constructions use
\begin{equation}
 K\equiv\prod_{a=1}^{6}s_{a,a+1}
 =s_{12}s_{23}s_{34}s_{45}s_{56}s_{61}.
 \label{eq:adjacent-product}
\end{equation}
All displayed rational expressions in the applications are written in generic external spinors. To obtain their shifted versions, replace each spinor by its deformed counterpart. Thus $T_i(z)$, $K(z)$, and any spinor-chain abbreviation with argument $z$ denote evaluations of the same functions, not new definitions. The final unshifted amplitudes are obtained at $z=0$.

For massless two-particle channels,
\begin{equation}
 s_{12}=-\ang{1}{2}\sq{1}{2}=0
 \quad\Longleftrightarrow\quad
 \begin{cases}
 \ang{1}{2}=0,\quad\sq{1}{2}\ne0,&\text{angle branch }(+),\\
 \sq{1}{2}=0,\quad\ang{1}{2}\ne0,&\text{square branch }(-).
 \end{cases}
 \label{eq:branches}
\end{equation}
The superscripts $+$ and $-$ on channel expressions label these branches, not external helicities. Both use the same full propagator $s_{12}$, but their sewn subamplitudes can differ. No extra branch label is needed for the three-particle cuts used in our examples.

In the all-outgoing convention, the internal momenta in Eq.~\eqref{eq:factorization} are $-P_I$ and $P_I$, with crossed helicities, and normalization and crossing phases are fixed by the examples. To construct $A_i$, eliminate the internal spinors in the sewn product on the cut, choose an expression for the pole coefficient in external spinors, and restore the factor $1/s_i$. After cancellation of the selected propagator, the pole coefficient is regular on the selected branch at generic kinematics, but may retain poles inherited from the subamplitudes. This use of an amplitude-like channel expression, including its propagator, is close to the conventions of Refs.~\cite{Britto:2005fq,Zhou:2014yaa}. We often display $s_IA_I$ to show the sewn pole coefficient without repeating its propagator.

The ALT deformation~\cite{Ema2024,Ema:2024rss} shifts different spinors according to helicity. It differs from the common-reference (anti-)holomorphic all-line deformation of Ref.~\cite{Cohen:2010mi}. For a massless ALT shift, let $h_a$ be the helicity of external leg $a$ and choose
\begin{equation}
 \begin{array}{lll}
 h_a<0:& |\hat a\rangle=|a\rangle,&
 |\hat a]=|a]+zc_a|\xi_a],\\[2pt]
 h_a>0:& |\hat a\rangle=|a\rangle+zc_a|\xi_a\rangle,&
 |\hat a]=|a],
 \end{array}
 \label{eq:alt}
\end{equation}
where $|\xi_a\rangle$ or $|\xi_a]$ is an auxiliary spinor. In bispinor notation, the momentum deformation is
\begin{equation}
 \hat p_a=p_a+zq_a,\qquad
 q_a=\begin{cases}
 c_a|a\rangle[\xi_a|,&h_a<0,\\
 c_a|\xi_a\rangle[a|,&h_a>0.
 \end{cases}
 \label{eq:alt-vectors}
\end{equation}
The coefficients $c_a$ are chosen so that $\sum_a q_a=0$. Each $q_a$ is null and orthogonal to $p_a$. Taking the auxiliary spinor to be the reference spinor of the corresponding external polarization keeps that polarization independent of $z$. With $q_I\equiv\sum_{a\in I}q_a$ and $P_I(z)=P_I(0)+zq_I$, the massless channel denominator is generically quadratic:
\begin{equation}
    s_I(z)=s_I(0)+2zP_I(0)\cdot q_I+z^2q_I^2.
 \label{eq:quadratic}
\end{equation}
No use will be made of its explicit roots.

If $z_{i,r}$ is a simple root of $s_i(z)$ on the selected branch, then
\begin{equation}
    \underset{z=z_{i,r}}{\Res}A_n(z)
    =\frac{\left.[s_i(z)A_i(z)]\right|_{z=z_{i,r}}}{s_i'(z_{i,r})}.
 \label{eq:jacobian}
\end{equation}
A channel can have more than one root on a branch, as occurs for ALT. Matching Eq.~\eqref{eq:factorization} as a cut identity matches every such residue without solving for the roots. The factor $1/s_i'(z_{i,r})$ distinguishes an ordinary $z$-residue from the sewn pole coefficient. In the usual linear BCFW recursion, the contour contribution additionally includes $-1/z_{i,r}$, giving the familiar unshifted propagator $1/s_i(0)$. Quadratic ALT channels instead have separate root weights~\cite{Britto:2005fq,Ema2024,Ema:2024rss}.

For the generic six-point ALT shifts considered here, every relevant internal propagator scales as $z^{-2}$. With fixed external polarizations, ordinary Yang--Mills tree power counting gives $A_6(z)=O(z^{-2})$ or better. Indeed a diagram with $v_3$ cubic and $v_4$ quartic vertices has $v_3+2v_4=4$ and scales at most as $z^{v_3-2(v_3+v_4-1)}=z^{-2}$.

The explicit retained terms have the stronger falloff $O(z^{-8})$. Angle brackets between negative-helicity legs and square brackets between positive-helicity legs are constant under the ALT shift. The spinor sandwiches appearing in these expressions have fixed negative-helicity angle spinors and positive-helicity square spinors at their ends, so they are at most linear in $z$. For generic shift parameters, each invariant in the displayed denominators has degree two in $z$.

In the constructions that start with three-particle channels, each initial term has numerator degree at most two and denominator degree ten. The final corrections in Eqs.~\eqref{eq:splitu3}, \eqref{eq:altu4} and~\eqref{eq:mixed-final} have numerator degree at most four and denominator degree twelve. In the second mixed route, Eq.~\eqref{eq:mixed-route2}, the three corrections have numerator degrees at most four, six and zero, and denominator degrees twelve, fourteen and eight, respectively. The two retained terms of Section~\ref{sec:split} have numerator degrees at most six and four and denominator degrees fourteen and twelve. The retained terms of Eqs.~\eqref{eq:alt-termwise} and~\eqref{eq:mixed-termwise} are likewise $O(z^{-8})$, as checked in Appendix~\ref{app:nmhv-checks}. Thus every retained term is $O(z^{-8})$.

These counts assume generic shift parameters. Degenerations with some $q_I^2=0$ require the boundary behavior to be checked separately.

For the split-helicity comparison we also use the BCFW shift
\begin{equation}
 |\hat1]=|1]+z|2],\qquad
 |\hat2\rangle=|2\rangle-z|1\rangle,
 \label{eq:bcfwshift}
\end{equation}
with all other spinors unchanged. Its nonconstant channel polynomials are linear. The same-helicity Yang--Mills deformation has vanishing boundary behavior~\cite{Britto:2005fq,Arkani-Hamed:2008bsc}. The reconstruction uses the same factorization identities under either deformation, but the set of finite $z$ poles that supplies the closure test can differ.

\section{Consistency, completion, and representative extraction}
\label{app:formal}

\subsection{Consistency and completion}
\label{sec:closure}

Let $\mathcal C$ be a finite list of the physical channel--branch conditions needed to test the result. It must cover every allowed finite deformation pole of candidate expressions, including branches on which the target coefficient is zero. For a test entry $c$, use $s_c,A_c$ and $\left.\cdots\right|_c$ for its propagator, channel expression and restriction. After $m$ terms, the closure test is
\begin{equation}
 \cut{s_c(S_m-A_c)}{c}=0
 \qquad\text{for every }c\in\mathcal C.
 \label{eq:closure-test}
\end{equation}
The test is an identity on each cut and therefore covers all deformation roots on it. No extra poles may be present. Denominators independent of $z$ must still be allowed physical ones.

The difference from the target is
\begin{equation}
 R_m(z)=A_n(z)-S_m(z).
 \label{eq:remainder}
\end{equation}
If the closure test holds, $R_m(z)$ has no finite poles. A rational function with this property is a polynomial in $z$. For a constructible deformation we require
\begin{equation}
 A_n(z)\longrightarrow0,\qquad S_m(z)\longrightarrow0
 \qquad(z\longrightarrow\infty).
 \label{eq:boundary-check}
\end{equation}
Then that polynomial vanishes, proving the following statement.

\begin{proposition}[Closure]
\label{prop:closure}
Let $A_n(z)$ and $S_m(z)$ be rational, with at most simple finite poles in the specified physical set. If Eq.~\eqref{eq:closure-test} holds at every possible finite pole and both functions vanish at infinity, then
\begin{equation}
 S_m(z)=A_n(z),\qquad A_n(0)=\sum_{i=1}^{m}T_i(0).
 \label{eq:completed-amplitude}
\end{equation}
\end{proposition}

This certifies a completed sum. We can also establish that an earlier admissible choice cannot prevent the next step. Let $\mathcal V$ be a fixed linear space, over kinematics-independent constants, of rational functions with the required mass dimension and little-group weights, only allowed physical simple poles, and vanishing behavior under the chosen deformation. Every shifted function in this space must also have at most simple finite poles. Tangencies or coincident roots that violate this condition are excluded. We call the elements of $\mathcal V$ admissible, following Section~\ref{sec:completion}. Assume $A_n\in\mathcal V$ and that $\mathcal C$ covers all possible finite poles of every function in $\mathcal V$.

\begin{proposition}[Consistency and finite completion]
\label{prop:consistency}
Starting from $S_0=0$, select an unmatched cut and choose $T_i\in\mathcal V$ satisfying Eqs.~\eqref{eq:update} and~\eqref{eq:preservation}. Such a choice always exists. Repeating these exact updates reaches $S_m=A_n$ after at most $|\mathcal C|$ updates. The completed amplitude is independent of the admissible representative choices and the order of the selected cuts.
\end{proposition}

\begin{proof}
The true remainder $R_{i-1}=A_n-S_{i-1}$ belongs to $\mathcal V$ by linearity. Factorization and the earlier matches give
\begin{equation}
 \cut{s_iR_{i-1}}{i}
 =\cut{s_i(A_i-S_{i-1})}{i},\qquad
 \cut{s_jR_{i-1}}{j}=0\quad(j<i).
 \label{eq:consistent-remainder}
\end{equation}
Thus the remainder is an admissible solution of the next matching problem. This is an existence proof; the construction obtains $T_i$ from the known channel expressions, without using the unknown amplitude as input. Any admissible choice leaves the new sum in $\mathcal V$ and preserves the earlier matches. Each update protects a new cut, giving the finite bound. Once all cuts match, the boundary condition follows from membership in $\mathcal V$, and Proposition~\ref{prop:closure} gives $S_m=A_n$.
\end{proof}

The statement bounds the number of updates, not the cost of finding a representative. A smaller numerator ansatz or an additional denominator restriction may exclude every solution of a particular step. That is a limitation of the chosen ansatz, not an inconsistency of the equations in $\mathcal V$. Our examples meet the sufficient boundary condition term by term; the target falloff is established independently in Appendix~\ref{sec:shifts} and Section~\ref{sec:massive}.

The role of representative freedom is especially transparent in Eq.~\eqref{eq:update}. Suppose an alternative $T_i+O_i$ is also admissible, with $O_i$ regular on the current and protected cuts but with a pole on a later cut. It adds that pole coefficient to $S_i$. The subtraction of $S_i$ at the later step then decreases the corresponding deficit by exactly the same amount. Within $\mathcal V$, the subsequent equations remain consistent, and the completed sum is unchanged. Individual terms need not have a unique numerator or a unique written form.

The stronger guarantee uses corrections in $\mathcal V$ throughout. One can instead work in a broader local class and check the boundary behavior only at the end; Proposition~\ref{prop:closure} certifies any sum that passes, but arbitrary intermediate choices in that broader class do not inherit Proposition~\ref{prop:consistency}. Finite-pole matching alone cannot remove a polynomial in $z$. Its coefficients can contain physical denominators independent of the deformation, so such a remainder is not automatically a contact interaction. Only after all kinematic factorization poles are excluded can the remaining local freedom be interpreted as contact terms. Independent local interactions or nonvanishing boundary contributions require further physical input~\cite{Cohen:2010mi,Feng:2015qna}.

\subsection{Finding the retained term}
\label{sec:extraction}

The pole restrictions specify the cancellations needed in a raw expression. First consider a common denominator made from distinct whole propagator factors:
\begin{equation}
 T_i^{\rm raw}=\frac{N_i^{\rm raw}}{s_i\,s_{<i}\,s_{>i}}.
 \label{eq:raw-denominator-form}
\end{equation}
Here $N_i^{\rm raw}$ is polynomial in external spinors, $s_i$ is the current propagator, $s_{<i}$ is the product of earlier protected propagator factors present in the denominator, and $s_{>i}$ is the product of remaining factors present there. These grouped symbols denote products, not single Mandelstam invariants. The groups have no common factor, and an empty product is one. Remaining factors can include allowed physical poles independent of $z$.

If spinor identities give
\begin{equation}
 N_i^{\rm raw}=s_{<i}N_i+s_iN_i^{\rm red},
 \label{eq:numerator-separation}
\end{equation}
with polynomial $N_i$ and $N_i^{\rm red}$, we can retain
\begin{equation}
 T_i=\frac{N_i}{s_i\,s_{>i}},\qquad
 E_i=\frac{N_i^{\rm red}}{s_{<i}\,s_{>i}}.
 \label{eq:denominator-extraction}
\end{equation}
The factor $s_{<i}$ cancels the protected poles from $T_i$, while $s_i$ cancels the current pole from $E_i$. The full numerator piece $s_iN_i^{\rm red}$ vanishes on the current cut; $N_i^{\rm red}$ itself need not. Both terms have only physical simple poles. The boundary condition must still be imposed on $T_i$ to use Proposition~\ref{prop:consistency}, or checked on the final sum to use Proposition~\ref{prop:closure}.

This whole-propagator separation is sufficient and is realized explicitly in the split-helicity example. A two-particle cut can require only one spinor factor to cancel, rather than the full invariant. In that case the same algebra is applied to the explicit angle or square factors, and regularity is tested on the selected branch; the cut equations always retain the full $s_i=-\ang{a}{b}\sq{a}{b}$ normalization. The ordered update does not require cancellation on the other branch. No existence claim is made for an arbitrarily restricted denominator choice. Partial fractions in $z$ can introduce unphysical poles in the external kinematics and do not by themselves establish locality.

One can also construct $T_i$ directly, omitting protected factors from its denominator and solving for a numerator with the required dimension and helicity weights. A specified denominator and polynomial degree give a finite numerator ansatz with kinematics-independent coefficients. If a parametrization spans an admissible space $\mathcal V$ containing the target, it inherits Proposition~\ref{prop:consistency}; a compact subspace requires its own representability check.

For example, in a finite numerical ansatz $T_i=\sum_\ell\alpha_\ell f_\ell$ with $f_\ell\in\mathcal V$, the conditions are linear:
\begin{equation}
 \begin{aligned}
 \left.\sum_\ell\alpha_\ell s_jf_\ell\right|_j&=0
 &&(j<i),\\
 \left.\sum_\ell\alpha_\ell s_if_\ell\right|_i
 &=\cut{s_i(A_i-S_{i-1})}{i}.
 \end{aligned}
 \label{eq:linear-realization}
\end{equation}
The earlier-cut equations define a nullspace; the current-cut equation is solved within it. An arbitrary projection of a raw expression into that nullspace is insufficient because it need not preserve the current coefficient. Cancel the selected pole before sampling generic points on each cut. Sampled agreement certifies the cut identities only with a justified interpolation bound or an exact algebraic verification. These linear equations and the spinor-algebra extraction realize the same ordered update. General automated basis selection and efficiency studies remain future work.

\section{Six-gluon NMHV details}
\label{app:nmhv}

\subsection{Split-helicity channel data and generic identities}
\label{app:split-details}

All quantities in this subsection and the next three refer to the split-helicity constructions of Sections~\ref{sec:split} and~\ref{sec:split-routes}.

Three useful identities are
\begin{align}
 \ang{1}{6}\sq{3}{4}X+\ang{1}{2}\sq{4}{5}Z&=-s_{612}Y,
 \label{eq:xyz1}\\
 \ang{5}{6}\sq{2}{3}X+\ang{4}{5}\sq{1}{2}Y&=-s_{123}Z,
 \label{eq:xyz2}\\
 \ang{3}{4}\sq{1}{6}Y+\ang{2}{3}\sq{5}{6}Z&=-s_{561}X,
 \label{eq:xyz3}
\end{align}
where $ X=\sand{3}{1+2}{6},\quad Y=\sand{1}{5+6}{4},\quad Z=\sand{5}{1+6}{2}$. They follow from momentum conservation and the two-component spinor identities, without imposing any factorization condition.

For the $561$ cut, write $P=P_{561}$ and $P^2=0$. The two four-point Parke--Taylor amplitudes give
\begin{equation}
 \cut{s_{561}A_{561}}{s_{561}=0}=
 \frac{\ang{2}{3}^3}{\ang{5}{6}\ang{6}{1}\ang{3}{4}}
 \frac{\ang{1}{P}}{\ang{2}{P}}
 \frac{\ang{1}{P}}{\ang{4}{P}}
 \frac{\ang{1}{P}}{\ang{5}{P}}.
 \label{eq:sewn561}
\end{equation}
The internal spinors can be eliminated on the cut using
\begin{equation}
 \frac{\ang{1}{P}}{\ang{2}{P}}=-\frac{Y}{\ang{2}{3}\sq{3}{4}},
 \qquad
 \frac{\ang{1}{P}}{\ang{4}{P}}=\frac{Y}{s_{23}},
 \qquad
 \frac{\ang{1}{P}}{\ang{5}{P}}
 =-\frac{\ang{1}{6}\sq{6}{5}}{s_{61}}.
 \label{eq:eliminateP}
\end{equation}
For example, multiplying numerator and denominator of the first ratio by $\sq{P}{4}$ and using $P_{561}=-P_{234}$ gives the first identity. The other ratios follow in the same way, with $P^2=0$. No pole location is needed. Substituting these identities into Eq.~\eqref{eq:sewn561}, and treating $612$ similarly, gives the following channel expressions, written with their propagators removed:
\begin{equation}
 s_{561}A_{561}=
 \frac{\ang{2}{3}^{2}\sq{5}{6}^{2}Y^2}{s_{23}s_{34}s_{56}s_{61}},
 \qquad
 s_{612}A_{612}=
 \frac{\ang{1}{2}^{2}\sq{4}{5}^{2}X^2}{s_{12}s_{34}s_{45}s_{61}}.
 \label{eq:splitdata}
\end{equation}
Restoring the propagators gives $T_1$ and $T_2$ of Eq.~\eqref{eq:splitt12}.

\paragraph{Two-particle data.}
The generic ALT deformation leaves $\ang{a}{b}$ fixed when legs $a$ and $b$ both have negative helicity and leaves $\sq{a}{b}$ fixed when both have positive helicity. For $A_6(---+++)$ it therefore reaches only the square branch of $s_{12}$ and $s_{23}$, only the angle branch of $s_{45}$ and $s_{56}$, and both branches of $s_{34}$ and $s_{61}$. Sewing the three- and five-point amplitudes and eliminating the internal spinor with $\ang{a}{P}/\ang{b}{P}=\sand{a}{P}{c}/\sand{b}{P}{c}$, or its parity conjugate on angle branches, determines the pole coefficients on these branches. We choose the following rational representatives, retaining the sandwiches $X$ and $Y$ shared with the three-particle terms:
\begin{align}
 s_{12}A_{12}^{-}&=\frac{\ang{1}{2}\ang{1}{6}\ang{2}{3}\sq{3}{4}\sq{4}{5}\sq{5}{6}s_{123}X^{2}}
 {s_{23}s_{34}s_{45}s_{56}s_{61}s_{612}},\nonumber\\[4pt]
 s_{23}A_{23}^{-}&=\frac{\ang{1}{2}\ang{2}{3}\ang{3}{4}\sq{1}{6}\sq{4}{5}\sq{5}{6}s_{123}Y^{2}}
 {s_{12}s_{34}s_{45}s_{56}s_{61}s_{561}},\nonumber\\[4pt]
 s_{34}A_{34}^{+}&=\frac{\ang{1}{2}\ang{1}{6}\ang{2}{3}\sq{3}{4}\sq{4}{5}\sq{5}{6}X^{2}}
  {s_{12}s_{45}s_{61}s_{561}s_{612}},\nonumber\\[4pt]
 s_{34}A_{34}^{-}&=\frac{\ang{1}{2}\ang{2}{3}\ang{3}{4}\sq{1}{6}\sq{4}{5}\sq{5}{6}Y^{2}}
  {s_{23}s_{56}s_{61}s_{561}s_{612}},\nonumber\\[4pt]
 s_{45}A_{45}^{+}&=\frac{\ang{1}{2}\ang{1}{6}\ang{2}{3}\sq{3}{4}\sq{4}{5}\sq{5}{6}s_{123}X^{2}}
 {s_{12}s_{23}s_{34}s_{56}s_{61}s_{612}},\nonumber\\[4pt]
 s_{56}A_{56}^{+}&=\frac{\ang{1}{2}\ang{2}{3}\ang{3}{4}\sq{1}{6}\sq{4}{5}\sq{5}{6}s_{123}Y^{2}}
 {s_{12}s_{23}s_{34}s_{45}s_{61}s_{561}},\nonumber\\[4pt]
 s_{61}A_{61}^{+}&=\frac{\ang{1}{2}\ang{2}{3}\ang{3}{4}\sq{1}{6}\sq{4}{5}\sq{5}{6}Y^{2}}
 {s_{23}s_{34}s_{56}s_{561}s_{612}},\nonumber\\[4pt]  s_{61}A_{61}^{-}&=\frac{\ang{1}{2}\ang{1}{6}\ang{2}{3}\sq{3}{4}\sq{4}{5}\sq{5}{6}X^{2}}
 {s_{12}s_{34}s_{45}s_{561}s_{612}}.
 \label{eq:splitalldata}
\end{align}
The first entry reproduces Eq.~\eqref{eq:splitdata12}. The other branches have vanishing coefficients by helicity selection. On $\ang{1}{2}=0$ and $\ang{2}{3}=0$ the three-point factor must be anti-MHV, which allows only one negative-helicity leg. On $\sq{4}{5}=0$ and $\sq{5}{6}=0$ it must be MHV, which allows only one positive-helicity leg. The $123$ channel is reached by the deformation, but its coefficient vanishes because the left four-point factor would have three negative-helicity legs. Together with Eq.~\eqref{eq:splitdata}, these are all the nonzero factorization data reached by the generic ALT deformation.

\subsection{The three-particle-first split-helicity route}
\label{app:split-routes}

This subsection gives the retained terms of the route of Section~\ref{sec:split-routes}. The $123$ channel coefficient vanishes for this helicity assignment. Sewing the four-point Parke--Taylor amplitudes on the $561$ and $612$ cuts and eliminating the internal spinors as in Appendix~\ref{app:split-details}, we choose the following retained terms, treating $561$ first and then $612$:
\begin{equation}
 T_1=\frac{\ang{2}{3}^{2}\sq{5}{6}^{2}Y^2}
 {s_{23}s_{34}s_{56}s_{61}s_{561}},\qquad
 T_2=\frac{\ang{1}{2}^{2}\sq{4}{5}^{2}X^2}
 {s_{12}s_{34}s_{45}s_{61}s_{612}}.
 \label{eq:splitt12}
\end{equation}
Here $T_1=A_{561}$ and $T_2=A_{612}$. Each is regular on the other's three-particle channel.

Next use the square branch $\sq{1}{2}=0$, with the channel expression $A_{12}^{-}$ of Eq.~\eqref{eq:splitdata12}.
Here $T_1$ is regular on the selected branch, so a raw deficit contribution is $T_3^{\rm raw}=A_{12}^{-}-T_2$. Eliminating $Z$ between Eqs.~\eqref{eq:xyz1} and~\eqref{eq:xyz2} gives the generic identity
\begin{align}
 X\bigl(&\ang{2}{3}\sq{5}{6}\ang{1}{6}\sq{3}{4}s_{123}
 -\ang{1}{2}\sq{4}{5}s_{23}s_{56}\bigr)
 \nonumber\\
 &=Y\ang{2}{3}\sq{5}{6}
 (s_{12}s_{45}-s_{612}s_{123}).
 \label{eq:splitidentity}
\end{align}
Substituting this identity into $T_3^{\rm raw}$ gives
\begin{equation}
 T_3^{\rm raw}=
 \frac{\ang{1}{2}\ang{2}{3}\sq{4}{5}\sq{5}{6}XY}
 {K\,s_{612}}\bigl(s_{12}s_{45}-s_{612}s_{123}\bigr).
 \label{eq:splitraw-factored}
\end{equation}
The term proportional to $s_{612}$ cancels the protected propagator; the term proportional to $s_{12}$ cancels the current propagator. This gives
\begin{align}
 T_3^{\rm raw}&=T_3+E_3,\nonumber\\
 T_3&=-\frac{s_{123}\ang{1}{2}\ang{2}{3}
 \sq{4}{5}\sq{5}{6}XY}{K},
 \label{eq:splitu3}\\
 E_3&=\frac{\ang{1}{2}\ang{2}{3}\sq{4}{5}\sq{5}{6}XY}
 {s_{23}s_{34}s_{56}s_{61}s_{612}}.
 \label{eq:splite3}
\end{align}
The excess $E_3$ is regular on the current $12$ branch but has a $612$ pole. Dropping it leaves $T_3$ regular on both protected three-particle channels, as in Eq.~\eqref{eq:extraction-example} with $s_j=s_{612}$.
The sum $T_1+T_2+T_3$ is Eq.~\eqref{eq:splitfinal}.

\subsection{The split-helicity BCFW construction}
\label{app:bcfw}

For the BCFW construction, write $T_{i,\mathrm{BCFW}}$ for the retained contribution at step $i$ and $S_{i,\mathrm{BCFW}}=\sum_{j=1}^{i}T_{j,\mathrm{BCFW}}$ for its partial sum. Bare $T_i$ denote the terms of Eqs.~\eqref{eq:splitt12} and~\eqref{eq:splitu3}, and the extra label distinguishes the construction sequence. Under Eq.~\eqref{eq:bcfwshift}, $X(z),Y(z),Z(z),s_{123}(z)$, and $s_{612}(z)$ are constant. The nonzero finite-pole data come from $561$ and $61$. The nominal $23$ channel reaches $\ang{\hat2}{3}=0$, whereas the nonzero factorization branch for the two negative-helicity legs is $\sq{2}{3}=0$. Its channel coefficient therefore vanishes on the branch reached by this shift. The ordered construction gives
\begin{equation}
 T_{1,\mathrm{BCFW}}=T_1,\qquad T_{2,\mathrm{BCFW}}=T_2+T_3,
 \qquad S_{2,\mathrm{BCFW}}=S_3.
 \label{eq:bcfw-main}
\end{equation}
After $561$, this route treats the square branch of $61$ without first protecting $612$, so $T_2+T_3$ can be retained as a single correction. The two steps are as follows.

The first retained contribution is $T_{1,\mathrm{BCFW}}=T_1$ from Eq.~\eqref{eq:splitt12}. For the second step, define the BCFW-invariant quantity
\begin{equation}
 W=\frac{s_{123}Y}{\ang{5}{6}\sq{2}{3}}
 -\frac{\ang{1}{2}\sq{4}{5}X}{s_{612}}.
 \label{eq:W}
\end{equation}
On the square branch $\sq{\hat1}{6}=0$, the $61$ channel expression has pole coefficient
\begin{equation}
 s_{61}A_{61}^{-}=
 \frac{\ang{1}{2}\ang{1}{6}\ang{2}{3}\sq{3}{4}\sq{4}{5}\sq{5}{6}X^2}
 {s_{12}s_{34}s_{45}s_{561}s_{612}}.
\end{equation}
Subtracting the earlier term gives $T_{2,\mathrm{BCFW}}^{\mathrm{raw}}=A_{61}^{-}-T_{1,\mathrm{BCFW}}$, or
\begin{align}
 s_{61}T_{2,\mathrm{BCFW}}^{\mathrm{raw}}
 &=\frac{\ang{2}{3}\sq{5}{6}}{s_{34}s_{561}}
 \left(\frac{\ang{1}{6}\sq{3}{4}X^2}{\ang{4}{5}\sq{1}{2}s_{612}}
 -\frac{Y^2}{\ang{5}{6}\sq{2}{3}}\right)\nonumber\\
 &=\frac{\ang{2}{3}\sq{5}{6}ZW}
 {\ang{4}{5}\sq{1}{2}s_{34}s_{561}}.
 \label{eq:bcfwdeficit}
\end{align}
Using Eq.~\eqref{eq:xyz3} and dividing by $s_{61}$ yields
\begin{equation}
 T_{2,\mathrm{BCFW}}^{\mathrm{raw}}
 =-\frac{XW}{\ang{4}{5}\sq{1}{2}s_{34}s_{61}}
 +\frac{YW}{\ang{4}{5}\sq{1}{2}\sq{3}{4}\ang{6}{1}s_{561}}.
 \label{eq:bcfwraw}
\end{equation}
The second term is regular on the current $\sq{\hat1}{6}=0$ branch. The first term has no $s_{561}$ pole and preserves the first match. We therefore retain
\begin{equation}
 T_{2,\mathrm{BCFW}}
 =-\frac{XW}{\ang{4}{5}\sq{1}{2}s_{34}s_{61}}=T_2+T_3,
 \label{eq:bcfwretained}
\end{equation}
where $T_2$ and $T_3$ on the right are the terms of Eqs.~\eqref{eq:splitt12} and~\eqref{eq:splitu3}. In the notation of Eq.~\eqref{eq:split-excess}, the first term of Eq.~\eqref{eq:bcfwraw} is the retained $T_{2,\mathrm{BCFW}}$ and the second is the excess $E_{2,\mathrm{BCFW}}$. Thus
\begin{equation}
\begin{aligned}
 &S_{2,\mathrm{BCFW}}
 =T_{1,\mathrm{BCFW}}+T_{2,\mathrm{BCFW}}\\
 ={}&
 \frac{\ang{2}{3}\sq{5}{6}\sand{1}{5+6}{4}^{2}}
 {\sq{2}{3}\ang{5}{6}s_{34}s_{61}s_{561}}
 \\
 &+\frac{\ang{1}{2}\sq{4}{5}\sand{3}{1+2}{6}^{2}}
 {\sq{1}{2}\ang{4}{5}s_{34}s_{61}s_{612}}
 \\
 &-\frac{s_{123}\sand{3}{1+2}{6}\sand{1}{5+6}{4}}
 {\sq{1}{2}\sq{2}{3}\ang{4}{5}\ang{5}{6}s_{34}s_{61}}
 =S_3.
\end{aligned}
\label{eq:two-constructions}
\end{equation}
The first summand is $T_{1,\mathrm{BCFW}}$, while the second and third together form $T_{2,\mathrm{BCFW}}$. Both retained BCFW contributions vanish as $1/z$ or faster, so the same sufficient function-space conditions apply with the BCFW boundary behavior. The apparent $\ang{\hat2}{3}$ pole cancels within the first term; the second has no such pole. Thus both nonzero channels and the zero $23$ channel close. This gives Eq.~\eqref{eq:splitfinal} in two retained steps, with three rational summands, without substituting a linear pole solution.

For comparison, conventional BCFW recursion gives another representation of the same split-helicity amplitude,
\begin{equation}
\begin{aligned}
 A_6^{\mathrm{BCFW}}
 ={}&
 \frac{\sand{1}{5+6}{4}^{3}}
 {s_{561}\sand{5}{1+6}{2}
 \sq{2}{3}\sq{3}{4}\ang{5}{6}\ang{6}{1}}
 \\
 &+\frac{\sand{3}{1+2}{6}^{3}}
 {s_{612}\sand{5}{1+6}{2}
 \sq{1}{2}\sq{6}{1}\ang{3}{4}\ang{4}{5}}.
\end{aligned}
\label{eq:conventionalbcfw}
\end{equation}
The superscript labels the representation, not a different amplitude. Its two terms share the spurious denominator $Z$. Their sum equals the local expression~\eqref{eq:splitfinal}; a short polynomial certificate is given in Appendix~\ref{app:splitproof}. The advantage of the construction here is the direct control of the physical-pole structure of the retained terms, rather than a reduction in the number of summands relative to the conventional BCFW form.

\subsection{An algebraic certificate for the split-helicity result}
\label{app:splitproof}

All quantities in this subsection refer to the split-helicity construction of Section~\ref{sec:split-routes}. Define the identity polynomials from Eqs.~\eqref{eq:xyz1}--\eqref{eq:xyz3}:
\begin{align*}
 \mathcal{I}_1&=\ang{1}{6}\sq{3}{4}X+\ang{1}{2}\sq{4}{5}Z+s_{612}Y=0,\\
 \mathcal{I}_2&=\ang{5}{6}\sq{2}{3}X+\ang{4}{5}\sq{1}{2}Y+s_{123}Z=0,\\
 \mathcal{I}_3&=\ang{3}{4}\sq{1}{6}Y+\ang{2}{3}\sq{5}{6}Z+s_{561}X=0.
\end{align*}
The difference between the local expression $S_3$ of Eq.~\eqref{eq:splitfinal} and the conventional BCFW representation of Eq.~\eqref{eq:conventionalbcfw} satisfies the polynomial identity
\begin{equation}
\begin{aligned}
 &\ang{5}{6}\sq{2}{3}\ang{4}{5}\sq{1}{2}
 s_{34}s_{61}s_{561}s_{612}Z
 \bigl(S_3-A_6^{\mathrm{BCFW}}\bigr)\\
 &\quad=\ang{4}{5}\sq{1}{2}s_{612}Y^2\mathcal{I}_3
 +\ang{5}{6}\sq{2}{3}s_{561}X^2\mathcal{I}_1\\
 &\qquad-s_{561}s_{612}XY\mathcal{I}_2=0.
\end{aligned}
 \label{eq:splitcertificate}
\end{equation}
This proves equality as rational functions and the cancellation of the spurious $Z$ pole. In particular, closure of the local construction can also be established from the conventional BCFW result without checking the additional ALT poles individually. This is an independent certificate of the resulting expression, not an input used to select its deficit representatives.

\subsection{Alternating-helicity data and verification}
\label{app:checks}

\subsubsection{Two-particle factorization data}

This subsection uses the alternating-helicity quantities of Sections~\ref{sec:fraction-basis} and~\ref{sec:alternating}. We list the channel expressions through their sewn pole coefficients $s_{ij}A_{ij}^{\pm}$. The superscripts $+$ and $-$ select $\ang{i}{j}=0$ and $\sq{i}{j}=0$, respectively; the physical cut data are the restrictions of these pole coefficients to those branches. Sewing the three- and five-point amplitudes with the conventions of Eq.~\eqref{eq:pt} gives
\begin{align}
 s_{12}A_{12}^{+}&=-\frac{\ang{1}{3}^{2}\ang{1}{6}\ang{3}{4}\ang{4}{5}\ang{5}{6}\sq{1}{2}\sq{2}{3}\sq{4}{6}^{4}}
 {s_{23}s_{34}s_{45}s_{56}s_{123}s_{612}},\nonumber\\[4pt]
 s_{12}A_{12}^{-}&=-\frac{\ang{1}{2}\ang{1}{6}\ang{3}{5}^{4}\sq{2}{3}\sq{2}{6}^{2}\sq{3}{4}\sq{4}{5}\sq{5}{6}}
 {s_{34}s_{45}s_{56}s_{61}s_{123}s_{612}},\nonumber\\[4pt]
 s_{23}A_{23}^{+}&=-\frac{\ang{1}{3}^{2}\ang{1}{6}\ang{3}{4}\ang{4}{5}\ang{5}{6}\sq{1}{2}\sq{2}{3}\sq{4}{6}^{4}}
 {s_{12}s_{45}s_{56}s_{61}s_{123}s_{561}},\nonumber\\[4pt]
 s_{23}A_{23}^{-}&=-\frac{\ang{1}{5}^{4}\ang{2}{3}\ang{3}{4}\sq{1}{2}\sq{1}{6}\sq{2}{4}^{2}\sq{4}{5}\sq{5}{6}}
 {s_{34}s_{45}s_{56}s_{61}s_{123}s_{561}},\nonumber\\[4pt]
 s_{34}A_{34}^{+}&=-\frac{\ang{1}{2}\ang{1}{6}\ang{2}{3}\ang{3}{5}^{2}\ang{5}{6}\sq{2}{6}^{4}\sq{3}{4}\sq{4}{5}}
 {s_{12}s_{45}s_{56}s_{61}s_{561}s_{612}},\nonumber\\[4pt]
 s_{34}A_{34}^{-}&=-\frac{\ang{1}{5}^{4}\ang{2}{3}\ang{3}{4}\sq{1}{2}\sq{1}{6}\sq{2}{4}^{2}\sq{4}{5}\sq{5}{6}}
 {s_{12}s_{23}s_{56}s_{61}s_{561}s_{612}},\nonumber\\[4pt]
 s_{45}A_{45}^{+}&=-\frac{\ang{1}{2}\ang{1}{6}\ang{2}{3}\ang{3}{5}^{2}\ang{5}{6}\sq{2}{6}^{4}\sq{3}{4}\sq{4}{5}}
 {s_{12}s_{23}s_{34}s_{61}s_{123}s_{612}},\nonumber\\[4pt]
 s_{45}A_{45}^{-}&=-\frac{\ang{1}{3}^{4}\ang{4}{5}\ang{5}{6}\sq{1}{2}\sq{1}{6}\sq{2}{3}\sq{3}{4}\sq{4}{6}^{2}}
 {s_{12}s_{23}s_{56}s_{61}s_{123}s_{612}},\nonumber\\[4pt]
 s_{56}A_{56}^{+}&=-\frac{\ang{1}{2}\ang{1}{5}^{2}\ang{2}{3}\ang{3}{4}\ang{4}{5}\sq{1}{6}\sq{2}{4}^{4}\sq{5}{6}}
 {s_{12}s_{23}s_{34}s_{61}s_{123}s_{561}},\nonumber\\[4pt]
 s_{56}A_{56}^{-}&=-\frac{\ang{1}{3}^{4}\ang{4}{5}\ang{5}{6}\sq{1}{2}\sq{1}{6}\sq{2}{3}\sq{3}{4}\sq{4}{6}^{2}}
 {s_{12}s_{23}s_{34}s_{45}s_{123}s_{561}},\nonumber\\[4pt]
 s_{61}A_{61}^{+}&=-\frac{\ang{1}{2}\ang{1}{5}^{2}\ang{2}{3}\ang{3}{4}\ang{4}{5}\sq{1}{6}\sq{2}{4}^{4}\sq{5}{6}}
 {s_{23}s_{34}s_{45}s_{56}s_{561}s_{612}},\nonumber\\[4pt]
 s_{61}A_{61}^{-}&=-\frac{\ang{1}{2}\ang{1}{6}\ang{3}{5}^{4}\sq{2}{3}\sq{2}{6}^{2}\sq{3}{4}\sq{4}{5}\sq{5}{6}}
 {s_{12}s_{23}s_{34}s_{45}s_{561}s_{612}}.
 \label{eq:alldatatable}
\end{align}
For the three-particle channels we can take $A_{123}=T_1$, $A_{561}=T_2$ and $A_{612}=T_3$ from Eq.~\eqref{eq:altt123}; their sewn coefficients are $s_{123}T_1$, $s_{561}T_2$ and $s_{612}T_3$ restricted to the corresponding cuts.

\subsubsection{The fourth-step identity}

The fourth retained term of Section~\ref{sec:alternating} is $T_4=N_4/K$. The input data fix the restriction of its numerator,
\begin{equation}
 \cut{N_4}{\ang{1}{2}=0}
 =\cut{K\bigl(A_{12}^{+}-T_1-T_3\bigr)}{\ang{1}{2}=0}.
 \label{eq:alt-numerator-cut}
\end{equation}
The current pole has been canceled before taking this restriction. Since $K$ has mass dimension twelve and the amplitude has dimension $-2$, $N_4$ has mass dimension ten and the alternating-helicity little-group weights. Each of $\mathsf{A}$, $\mathsf{B}$ and $\mathsf{C}$ has mass dimension four and carries one angle spinor of every negative-helicity leg and one square spinor of every positive-helicity leg, so quadratic products of them times the nine channel invariants of Appendix~\ref{sec:shifts} have the dimension and weights of $N_4$. Multiples of $s_{12}$ vanish on the current cut and cannot be fixed by it, so we set their coefficients to zero as a representative choice. Imposing Eq.~\eqref{eq:alt-numerator-cut} on the remaining ansatz, after clearing the $s_{123}$ and $s_{612}$ denominators, fixes its coefficients and gives Eq.~\eqref{eq:altu4}. The ansatz is not claimed to be complete, but within it the cut condition alone selects this numerator.

We use the structures $\mathsf{A},\mathsf{B},\mathsf{C}$ of Eq.~\eqref{eq:alt-blocks}. The polynomial representative in Eq.~\eqref{eq:alt-numerator-cut} is $N_4=s_{612}\mathsf{A}\mathsf{B}+s_{561}\mathsf{A}\mathsf{C}+s_{123}\mathsf{B}\mathsf{C}$. Indeed $KT_1=\mathsf{A}^2s_{34}s_{61}/s_{123}$ and $KT_3=\mathsf{C}^2s_{23}s_{56}/s_{612}$. Substituting these into the known cut numerator and multiplying its equality to $N_4$ by $s_{123}s_{612}$ gives the following identity:
\begin{align}
 0={}&-\ang{1}{3}^{2}\ang{6}{1}^{2}\sq{1}{2}\sq{4}{6}^{4}
 \ang{3}{4}\ang{4}{5}\ang{5}{6}\sq{2}{3}\sq{6}{1}
 \nonumber\\
 &-s_{612}\mathsf{A}^2s_{34}s_{61}-s_{123}\mathsf{C}^2s_{23}s_{56}
 -s_{123}s_{612}N_4
 \quad\text{on }\ang{1}{2}=0.
 \label{eq:altpolynomial}
\end{align}
This identity can be checked entirely in polynomial algebra. For example, a generic chart on the angle branch is
\begin{equation}
 \begin{array}{c|cccccc}
 a&1&2&3&4&5&6\\ \hline
 \lambda_a&(1,0)&(\tau,0)&(0,1)&(1,\beta)&(1,\delta)&(1,\phi)\\
 \widetilde\lambda_a&
 (-\tau\rho-1-\mu,-\tau\sigma-\nu-1)&
 (\rho,\sigma)&(-\beta-\delta\mu,-\delta\nu-\phi)&
 (1,0)&(\mu,\nu)&(0,1)
 \end{array}
 \label{eq:chart}
\end{equation}
where the eight parameters are unconstrained. The angle spinors of legs $1$ and $2$ are proportional, which places the kinematics on the cut $\ang{1}{2}=0$. The square spinors of legs $1$ and $3$ are then fixed by momentum conservation. The rows display the two-component spinors $\lambda_a=|a\rangle$ and $\widetilde\lambda_a=|a]$. Use $\ang{a}{b}=\det(\lambda_a,\lambda_b)$ and $\sq{a}{b}=-\det(\widetilde\lambda_a,\widetilde\lambda_b)$. Independent changes of spinor basis and little-group rescalings put a dense open subset of the cut in this form. Every term in Eq.~\eqref{eq:altpolynomial} has the same transformation weights, so a polynomial verification in this chart suffices.

Expansion of Eq.~\eqref{eq:altpolynomial} gives zero coefficient for every monomial. Relabeling the chart and interchanging the two types of spinors similarly checks all twelve identities
\begin{equation}
 \cut{s_{ij}(S_4-A_{ij}^{\pm})}{ij^\pm}=0,\qquad
 ij\in\{12,23,34,45,56,61\},
\end{equation}
against Eq.~\eqref{eq:alldatatable}, where the restriction $ij^\pm$ means the corresponding angle or square branch. This is a symbolic check, not a finite sampling of the cut. The three triple-channel identities follow from the denominators of Eq.~\eqref{eq:altt123}: the other two terms and $T_4$ are regular on each selected triple channel. Together these give the fifteen entries of the closure set
\begin{equation}
 \mathcal C=\bigl\{123,561,612,12^{\pm},23^{\pm},34^{\pm},
 45^{\pm},56^{\pm},61^{\pm}\bigr\}.
 \label{eq:altclosure}
\end{equation}
Here $ij^\pm$ denotes the two pairs $(ij,+)$ and $(ij,-)$, while three-particle labels have no branch superscript.

\subsection{Mixed-helicity routes and channel data}
\label{app:mixed}

All quantities in this subsection refer to the mixed-helicity configuration of Sections~\ref{sec:fraction-basis} and~\ref{sec:mixed}. In the first route of Section~\ref{sec:mixed}, the fourth term uses quadratic products of the spinor structures squared in the three-particle terms, multiplied by the same channel invariants as in Section~\ref{sec:alternating}, with $s_{12}$ omitted. Its coefficients are fixed by matching the $\sq{1}{2}=0$ deficit. In the second route, the first term of Eq.~\eqref{eq:mixed-route2} is the channel expression $A_{12}^{-}$ itself. The second term excludes $s_{12}$ from its denominator, and the third excludes both $s_{12}$ and $s_{56}$. At the intermediate stages, freedom left by the current cut can be used to match additional branches. The completed sum in Eq.~\eqref{eq:mixed-route2} reproduces the factorization data below and equals Eq.~\eqref{eq:mixed-final}.

\paragraph{Factorization data.}
For $A_6(1^-,2^-,3^+,4^-,5^+,6^+)$ the generic ALT deformation reaches only the square branch of $s_{12}$ and only the angle branch of $s_{56}$. It reaches both branches of the other four adjacent invariants and all three three-particle channels. Sewing the three- and five-point amplitudes as for the split configuration determines the pole coefficients on these branches. We choose rational representatives that retain the three sandwiches appearing in Eq.~\eqref{eq:mixed-final}; their restrictions to the indicated branches equal the sewn products:
\begin{align}
 s_{12}A_{12}^{-}&=\frac{\ang{1}{2}\ang{1}{6}\ang{2}{3}\sq{3}{4}\sq{4}{5}\sq{5}{6}\sand{4}{1+2}{3}^{2}\sand{4}{1+2}{6}^{2}}
 {s_{23}s_{34}s_{45}s_{56}s_{61}s_{123}s_{612}},\nonumber\\[4pt]
 s_{56}A_{56}^{+}&=\frac{\ang{1}{2}\ang{2}{3}\ang{3}{4}\sq{1}{6}\sq{4}{5}\sq{5}{6}\sand{1}{5+6}{3}^{2}\sand{4}{1+2}{3}^{2}}
 {s_{12}s_{23}s_{34}s_{45}s_{61}s_{123}s_{561}},
 \label{eq:mixeddata1256}
\end{align}
and
\begin{align}
 s_{23}A_{23}^{+}&=\frac{\ang{1}{2}\ang{1}{6}\ang{2}{4}^{2}\ang{4}{5}\sq{2}{3}\sq{3}{4}\sq{5}{6}^{3}}
 {s_{34}s_{45}s_{61}s_{123}s_{561}},\nonumber\\[4pt]
s_{23}A_{23}^{-}&=-\frac{\ang{1}{2}\ang{1}{4}^{2}\ang{2}{3}\sq{1}{6}\sq{3}{4}\sq{4}{5}\sq{5}{6}\sand{4}{1+2}{3}^{2}}{s_{12}s_{45}s_{56}s_{61}s_{123}s_{561}},\nonumber\\[4pt]
 s_{34}A_{34}^{+}&=\frac{\ang{1}{2}\ang{1}{6}\ang{2}{4}^{2}\ang{4}{5}\sq{2}{3}\sq{3}{4}\sq{5}{6}^{3}}
 {s_{12}s_{23}s_{61}s_{561}s_{612}},\nonumber\\[4pt]
 s_{34}A_{34}^{-}&=\frac{\ang{1}{2}^{3}\ang{3}{4}\ang{4}{5}\sq{1}{6}\sq{2}{3}\sq{3}{5}^{2}\sq{5}{6}}
 {s_{45}s_{56}s_{61}s_{561}s_{612}},\nonumber\\[4pt]
s_{45}A_{45}^{+}&=-\frac{\ang{1}{2}\ang{1}{6}\ang{2}{3}\ang{3}{4}\sq{3}{6}^{2}\sq{4}{5}\sq{5}{6}\sand{4}{1+2}{3}^{2}}
  {s_{12}s_{23}s_{56}s_{61}s_{123}s_{612}},\nonumber\\[4pt]
 s_{45}A_{45}^{-}&=\frac{\ang{1}{2}^{3}\ang{3}{4}\ang{4}{5}\sq{1}{6}\sq{2}{3}\sq{3}{5}^{2}\sq{5}{6}}
 {s_{23}s_{34}s_{61}s_{123}s_{612}},\nonumber\\[4pt]
s_{61}A_{61}^{+}&=-\frac{\ang{1}{2}\ang{2}{3}\ang{3}{4}\ang{4}{5}\sq{1}{6}\sq{3}{5}^{2}\sq{5}{6}\sand{1}{5+6}{3}^{2}}
  {s_{23}s_{34}s_{45}s_{56}s_{561}s_{612}},\nonumber\\[4pt]
 s_{61}A_{61}^{-}&=-\frac{\ang{1}{2}\ang{1}{6}\ang{2}{4}^{2}\sq{2}{3}\sq{3}{4}\sq{4}{5}\sq{5}{6}\sand{4}{1+2}{6}^{2}}
  {s_{12}s_{23}s_{34}s_{45}s_{561}s_{612}}.
 \label{eq:mixeddata}
\end{align}
The three-particle coefficients are $s_{123}T_1$, $s_{561}T_2$ and $s_{612}T_3$, with $T_1,T_2,T_3$ the first three fractions of Eq.~\eqref{eq:mixed-final}. The coefficients on $\ang{1}{2}=0$ and $\sq{5}{6}=0$ vanish by helicity selection, and the deformation does not reach these branches. Parity combined with the relabeling $i\to7-i$ maps the configuration to itself. It exchanges $12^{-}$ with $56^{+}$, $23^{\pm}$ with $45^{\mp}$, $34^{+}$ with $34^{-}$ and $61^{+}$ with $61^{-}$, and the entries above are related accordingly.

\subsection{Independent checks of the six-gluon amplitudes}
\label{app:nmhv-checks}

We also evaluated the alternating closure identities at twelve exact rational points on each of the fifteen channel--branch conditions, for 180 cut checks in total. This supplies an independent implementation of the restrictions and denominator cancellations. The symbolic check of Appendix~\ref{app:checks} establishes closure against the factorization data in Eq.~\eqref{eq:alldatatable}; it does not replace their lower-point origin.

We independently checked the ALT falloff at four rational kinematic points, constructing a momentum-conserving shift for each helicity configuration at each point. All nine channel invariants were quadratic in $z$. Exact polynomial degree calculations gave a large-$z$ exponent of $-8$ for every retained term and every rational summand in Table~\ref{tab:nmhv}.

For split helicity, the generic identities, both deficit decompositions, and equality to Eq.~\eqref{eq:conventionalbcfw} were checked at eight exact rational momentum-conserving points and five rational BCFW-shift values per point. The two conventional BCFW channel coefficients and the ALT $\sq{1}{2}=0$ input were also checked independently by lower-point sewing at eight cut points each. Explicit pole substitution is useful for this independent comparison, but is not used by the construction in Section~\ref{sec:split-routes}.

Power counting establishes the collinear statements of Sections~\ref{sec:collinear} and~\ref{sec:routes} and of Table~\ref{tab:nmhv} for generic limits, and the same holds for Eq.~(5.4) of Ref.~\cite{Mangano:1987xk}. A bracket scales as $\lambda$ when both of its legs lie in the collinear set or one of them is the soft leg. A two-particle invariant $s_{ij}$ scales as $\lambda^{2}$ under the same condition on $i$ and $j$. A three-particle invariant scales as $\lambda^{2}$ when its legs or their complement form the collinear set. All remaining bracket and channel-invariant factors are generically finite and nonzero. Denominators contain only such factors, so their scaling is exact, while counting numerator factors gives a lower bound. A sandwich $\sand{a}{P_J}{d}=-\sand{a}{P_{J'}}{d}$, with $J'$ the remaining legs, is counted in the form with more powers of $\lambda$. In each excess two-particle limit of Table~\ref{tab:nmhv}, some summand has the full $s_{i,i+1}$ in its denominator and a numerator that does not vanish in the limit, so it grows as $\lambda^{-2}$.

Finally, eight generic rational momentum-twistor points were used to compare the split-, alternating- and mixed-helicity amplitudes, including both mixed-helicity routes, with the gluon projection of Ref.~\cite{Arkani-Hamed:2010wgm}, Eqs.~(68)--(69). Split helicity was also compared with its Eq.~(70). The three summands of Eq.~\eqref{eq:splitfinal-bracket} agree individually with its three nonzero terms. The six summands of Eq.~\eqref{eq:mixed-termwise} agree individually with the gluon components of the noncyclic triangulation with suspension point $(2356)$, as an exact rational identity. All totals agreed exactly, with no floating-point tolerance or fitted normalization. These tests provide independent comparisons with known expressions. The split identity~\eqref{eq:splitcertificate} and the symbolic alternating cut identities provide the algebraic closure checks.

\section{Massive factorization data and representative extraction}
\label{app:massive}

The following formulas use the conventions and physical inputs of Section~\ref{sec:massive}. To display the channel data without introducing another residue symbol, $s_{ai}A_{ai}$ below denotes a representative of the sewn coefficient, whose equality to the lower-point product is required on $s_{ai}=0$. Its continuation away from the cut is not unique.

\subsection{Four-point data and representative extraction}
At four points, sewing the cubic amplitudes of Eq.~\eqref{eq:massive-cubic} with the stated internal-state sum gives the following representatives. For $A_4(\mathbf{1},\bar{\mathbf{2}},3^+,4^+)$, they are
\begin{equation}
\begin{aligned}
 s_{13}A_{13}
 &=\frac{\langle\mathbf{12}\rangle^3[34]^2}{m\,s_{14}},\\
 s_{14}A_{14}
 &=\frac{\langle\mathbf{12}\rangle^3[34]^2}{m\,s_{13}}.
\end{aligned}
\label{eq:p32-4-data-pp}
\end{equation}
For $A_4(\mathbf{1},\bar{\mathbf{2}},3^+,4^-)$, we choose
\begin{equation}
\begin{aligned}
 s_{13}A_{13}
 &=-\frac{\bigl(\langle\mathbf{1}4\rangle[3\mathbf{2}]
 +\langle\mathbf{2}4\rangle[3\mathbf{1}]\bigr)^2
 \langle\mathbf{1}|p_1+p_3|\mathbf{2}]}{m^2s_{14}},\\
 s_{14}A_{14}
 &=-\frac{\bigl(\langle\mathbf{1}4\rangle[3\mathbf{2}]
 +\langle\mathbf{2}4\rangle[3\mathbf{1}]\bigr)^2
 [\mathbf{1}|p_1+p_4|\mathbf{2}\rangle}{m^2s_{13}}.
\end{aligned}
\label{eq:p32-4-data-pm}
\end{equation}
The channel expressions $A_{13}$ and $A_{14}$ refer to the photon helicities specified in each case. For equal photon helicities, Eq.~\eqref{eq:p32-4-data-pp} gives the same rational function for both channel expressions. Retaining $T_1=A_{13}$ therefore matches both channels and gives Eq.~\eqref{eq:p32-4-pp-result}.

For opposite photon helicities, we again retain $T_1=A_{13}$, now using Eq.~\eqref{eq:p32-4-data-pm}. Its coefficient on $s_{14}=0$ does not yet match the sewn data. The raw correction $T_2^{\mathrm{raw}}=A_{14}-T_1$ supplies this deficit but still carries the protected $s_{13}$ pole. Momentum conservation and the massive Dirac equations give the generic identity
\begin{equation}
\begin{aligned}
 &m^2\bigl(\langle\mathbf{1}4\rangle[3\mathbf{2}]
 +\langle\mathbf{2}4\rangle[3\mathbf{1}]\bigr)
 \bigl(\langle\mathbf{1}|p_1+p_3|\mathbf{2}]
 -[\mathbf{1}|p_1+p_4|\mathbf{2}\rangle\bigr)\\
 &\quad=s_{13}\langle\mathbf{1}4\rangle[3\mathbf{2}]
 [\mathbf{1}|p_1+p_4|\mathbf{2}\rangle
 -s_{14}\langle\mathbf{2}4\rangle[3\mathbf{1}]
 \langle\mathbf{1}|p_1+p_3|\mathbf{2}].
\end{aligned}
\label{eq:p32-4-extraction-identity}
\end{equation}
This separates the raw correction into
\begin{equation}
\begin{aligned}
 T_2^{\mathrm{raw}}&=A_{14}-T_1=T_2+E_2,\\
 T_2&=
 \frac{\bigl(\langle\mathbf{1}4\rangle[3\mathbf{2}]
 +\langle\mathbf{2}4\rangle[3\mathbf{1}]\bigr)
 \langle\mathbf{1}4\rangle[3\mathbf{2}]
 [\mathbf{1}|p_1+p_4|\mathbf{2}\rangle}
 {m^4s_{14}},\\
 E_2&=-
 \frac{\bigl(\langle\mathbf{1}4\rangle[3\mathbf{2}]
 +\langle\mathbf{2}4\rangle[3\mathbf{1}]\bigr)
 \langle\mathbf{2}4\rangle[3\mathbf{1}]
 \langle\mathbf{1}|p_1+p_3|\mathbf{2}]}
 {m^4s_{13}}.
\end{aligned}
\label{eq:p32-4-extraction}
\end{equation}
The excess $E_2$ is regular on $s_{14}=0$, so dropping it leaves the current pole coefficient unchanged. The retained $T_2$ is regular on the protected channel $s_{13}=0$. Thus $T_1+T_2$ matches both channels and reproduces the two terms in Eq.~\eqref{eq:p32-4-pm-result}.

For the transverse configurations specified in Section~\ref{sec:massive}, the external spinors appearing in these expressions are fixed under the ALT deformation. Each momentum sandwich is at most linear in $z$, while $s_{13}(z)$ and $s_{14}(z)$ are quadratic for generic shift parameters. Hence $T_1(z)=O(z^{-3})$ and $T_2(z)=O(z^{-1})$, so both retained terms vanish at infinity. For equal photon helicities, $[34]$ and $\langle\mathbf{12}\rangle$ are also fixed, so Eq.~\eqref{eq:p32-4-pp-result} is $O(z^{-4})$.

\subsection{Five-point data and representative extraction}
For the same-helicity amplitude $A_5(\mathbf{1},2^+,3^+,4^+,\bar{\mathbf{5}})$, let $i\in\{2,3,4\}$ and $\{j,k\}=\{2,3,4\}\setminus\{i\}$. Sewing the cubic amplitudes of Eq.~\eqref{eq:massive-cubic} to the four-point amplitude of Eq.~\eqref{eq:p32-4-pp-result} gives the representatives
\begin{equation}
\begin{aligned}
 s_{5i}A_{5i}
 &=\frac{\langle\mathbf{15}\rangle^3[jk]^2[i|p_1p_5|i]}
 {m\,s_{12}s_{13}s_{14}},\\
 s_{1i}A_{1i}
 &=\frac{\langle\mathbf{15}\rangle^3[jk]^2[i|p_1p_5|i]}
 {m\,s_{52}s_{53}s_{54}}.
\end{aligned}
\label{eq:p32-5-data-ppp}
\end{equation}
These two formulas supply the coefficients on all six channels. Selecting $52$, $53$ and then $54$, we retain $T_1=A_{52}$, $T_2=A_{53}$ and $T_3=A_{54}$. Each is regular on the other two selected channels, so no protected-pole subtraction is needed. Their sum $S_3=T_1+T_2+T_3$ is Eq.~\eqref{eq:p32-5-ppp-result} and also matches the remaining coefficients:
\begin{equation}
 \cut{s_{1i}\bigl(A_{1i}-S_3\bigr)}{s_{1i}=0}=0,
 \qquad i=2,3,4.
 \label{eq:p32-5-ppp-left-matches}
\end{equation}
Thus no further retained correction is required.

For the mixed-helicity amplitude $A_5(\mathbf{1},2^+,3^+,4^-,\bar{\mathbf{5}})$, the six coefficients are
\begin{equation}
\begin{aligned}
 s_{52}A_{52}&=\frac{[2|p_1p_5|2]}{m^6s_{12}s_{13}s_{14}}
 \bigl(m\langle\mathbf{1}4\rangle[3\mathbf{5}]+m\langle\mathbf{5}4\rangle[3\mathbf{1}]+\langle\mathbf{1}4\rangle[32]\langle2\mathbf{5}\rangle\bigr)\\
 &\quad\times\Bigl(m^2\bigl(m\langle\mathbf{1}4\rangle[3\mathbf{5}]+m\langle\mathbf{5}4\rangle[3\mathbf{1}]+\langle\mathbf{1}4\rangle[32]\langle2\mathbf{5}\rangle\bigr)\\
 &\qquad\times\bigl(m\langle\mathbf{15}\rangle+[\mathbf{1}4]\langle\mathbf{5}4\rangle\bigr)
 +s_{14}\langle\mathbf{5}4\rangle[3\mathbf{1}]\\
 &\qquad\times\bigl(m\langle\mathbf{1}|p_1+p_3|\mathbf{5}]+\langle\mathbf{1}|p_1+p_3|2]\langle2\mathbf{5}\rangle\bigr)\Bigr),\\
 s_{53}A_{53}&=(s_{52}A_{52})\big|_{2\leftrightarrow3},\\
 s_{54}A_{54}&=\frac{[23]^2\langle4|p_1p_5|4\rangle\bigl(m\langle\mathbf{15}\rangle+\langle\mathbf{1}4\rangle[4\mathbf{5}]\bigr)^3}{m^4s_{12}s_{13}s_{14}} .
\end{aligned}
\label{eq:p32-5-data-ppm-right}
\end{equation}

\begin{equation}
\begin{aligned}
 s_{12}A_{12}&=\frac{[2|p_1p_5|2]}{m^6s_{52}s_{53}s_{54}}
 \bigl(m\langle\mathbf{1}4\rangle[3\mathbf{5}]+m\langle\mathbf{5}4\rangle[3\mathbf{1}]+\langle\mathbf{5}4\rangle\langle\mathbf{1}2\rangle[23]\bigr)\\
 &\quad\times\Bigl(m^2\bigl(m\langle\mathbf{1}4\rangle[3\mathbf{5}]+m\langle\mathbf{5}4\rangle[3\mathbf{1}]+\langle\mathbf{5}4\rangle\langle\mathbf{1}2\rangle[23]\bigr)\\
 &\qquad\times\bigl(m\langle\mathbf{15}\rangle+\langle\mathbf{1}4\rangle[4\mathbf{5}]\bigr)
 -s_{54}\langle\mathbf{1}4\rangle[3\mathbf{5}]\\
 &\qquad\times\bigl(m\langle\mathbf{5}|p_5+p_3|\mathbf{1}]+\langle\mathbf{5}|p_5+p_3|2]\langle2\mathbf{1}\rangle\bigr)\Bigr),\\
 s_{13}A_{13}&=(s_{12}A_{12})\big|_{2\leftrightarrow3},\\
 s_{14}A_{14}&=\frac{[23]^2\langle4|p_1p_5|4\rangle\bigl(m\langle\mathbf{15}\rangle+[\mathbf{1}4]\langle\mathbf{5}4\rangle\bigr)^3}{m^4s_{52}s_{53}s_{54}} .
\end{aligned}
\label{eq:p32-5-data-ppm-left}
\end{equation}

The representative separation uses identities following from momentum conservation and the massive Dirac equations:
\begin{equation}
\begin{aligned}
 {}[i|p_1p_5|i]\langle i\mathbf{5}\rangle&=-m\,s_{1i}[i\mathbf{5}]+s_{5i}[i|p_1|\mathbf{5}\rangle,\\
 \langle4|p_1p_5|4\rangle[4\mathbf{5}]&=-m\,s_{14}\langle4\mathbf{5}\rangle+s_{54}\langle4|p_1|\mathbf{5}],\\
 \langle4|p_1p_5|4\rangle[\mathbf{1}4]&=m\,s_{54}\langle\mathbf{1}4\rangle+s_{14}\langle4|p_5|\mathbf{1}].
\end{aligned}
\label{eq:p32-5-red}
\end{equation}

With $i=2$, the first identity replaces a factor $[2|p_1p_5|2]\langle2\mathbf{5}\rangle$ by a term proportional to $s_{12}$ and a term proportional to $s_{52}$. After division by the current propagator, the latter is regular on $s_{52}=0$ and is dropped as the excess $E_1$. Applying the identity to each occurrence in $A_{52}$ gives $T_1$ of Eq.~\eqref{eq:p32-5-ppm-UE1}, and exchanging $2$ and $3$ gives $T_2$. The second identity performs the corresponding reduction on the $54$ channel and gives $T_3$ of Eq.~\eqref{eq:p32-5-ppm-UE3}. Retaining the unreduced channel expressions instead leads to a longer fourth term.

For the fourth step, define $P=\cut{s_{13}s_{14}\,s_{12}\bigl(A_{12}-S_3\bigr)}{s_{12}=0}$ by clearing the remaining denominators of the deficit. We show that $P$ has degree at most one along an auxiliary deformation and determine it from its values on two double cuts. We then choose an off-cut polynomial representative $N_4$ whose restriction equals $P$. 

Consider the auxiliary deformation $|3\rangle\to|3\rangle-w|4\rangle$, $|4]\to|4]+w|3]$, used only to analyze the function on the current cut. It leaves $p_1$, $p_2$ and $p_5$ unchanged and therefore stays on the cut, while $s_{13}$ and $s_{14}$ become linear in $w$ with slopes $-\langle4|p_1|3]$ and $\langle4|p_1|3]$. On this cut, $[2|p_1p_5|2]$ is proportional to $s_{52}$, canceling the possible $s_{52}$ pole in both the sewn coefficient and the contribution from $T_1$. The other two retained terms have no $s_{52}$ pole. Since $T_2$ and $T_3$ already match the $53$ and $54$ channels, compatibility of the two orders of factorization makes their double residues equal to those of the sewn coefficient. The $s_{53}$ and $s_{54}$ poles therefore cancel in the deficit, so $P$ is a polynomial in $w$. 

Counting the spinors $|3\rangle$ and $|4]$ against the propagators shows that every term of $s_{12}A_{12}$ and of the $s_{12}$ residues of $T_1$, $T_2$ and $T_3$ stays bounded as $w\to\infty$. Hence $P$ has degree at most two. On this cut, define $x_2$ by $p_1|2]=m x_2|2\rangle$. The constant limit of the deficit is proportional to
\begin{equation}
 [23]^2\langle\mathbf{1}4\rangle
 +\frac{x_2}{m}\langle\mathbf{1}|p_1+p_2|3]\langle4|p_1|3]
 +x_2[3\mathbf{1}]\langle4|p_5|3],
\end{equation}
which vanishes by momentum conservation, the Schouten identity and the massive Dirac equation. Hence $P(w)$ has degree at most one. This cancellation is a property of the reduced representatives. If $A_{52}$, $A_{53}$ and $A_{54}$ are retained instead, the limit survives and $P$ is quadratic.

A polynomial of degree at most one is fixed by its values at the distinct zeros of $s_{14}(w)$ and $s_{13}(w)$ for generic kinematics. Since $s_{12}A_{12}$ has neither pole, these values are $-s_{13}$ and $-s_{14}$ times the corresponding double residues of $S_3$. At $s_{14}=0$ only the parts of $T_1$ and $T_2$ proportional to $m\langle\mathbf{15}\rangle+[\mathbf{1}4]\langle\mathbf{5}4\rangle$ and the first term of $T_3$ contribute. Evaluating their sum with the third identity of Eq.~\eqref{eq:p32-5-red} gives the restriction of $N_4=s_{12}s_{13}s_{14}T_4$ to this double cut, with $T_4$ given in Eq.~\eqref{eq:p32-5-ppm-U4}. On the double cut $s_{12}=s_{13}=0$, define $x_i$ by $p_1|i]=m x_i|i\rangle$ for $i=2,3$. The massive Dirac equations, $\det p_1=m^2$ and momentum conservation then give
\begin{equation}
 [i\mathbf{1}]=x_i\langle\mathbf{1}i\rangle,\qquad
 [i|p_1p_5|i]=-m\,x_i\,s_{5i},\qquad
 x_2x_3\,s_{54}=[23]^2 .
 \label{eq:p32-5-dcut13}
\end{equation}
With these relations the double residue at $s_{13}=0$ contains, besides the expression found at $s_{14}=0$, terms with a pole at $s_{54}$. Their numerator depends on the photons $2$ and $3$ through $p_2+p_3$ and through $\langle\mathbf{1}2\rangle\langle\mathbf{1}3\rangle$. The $p_2+p_3$ part is proportional to $s_{54}$ by the identity
\begin{equation}
\begin{aligned}
 &m\langle\mathbf{15}\rangle^2\langle4|p_2+p_3|\mathbf{1}]
 +\langle\mathbf{1}4\rangle\bigl(\langle\mathbf{1}4\rangle[4\mathbf{5}]-[\mathbf{1}4]\langle\mathbf{5}4\rangle\bigr)\bigl(2m\langle\mathbf{15}\rangle+\langle\mathbf{1}4\rangle[4\mathbf{5}]\bigr)\\
 &\quad+\bigl(\langle\mathbf{1}4\rangle\langle\mathbf{1}|p_2+p_3|\mathbf{5}]+\langle\mathbf{5}4\rangle\langle\mathbf{1}|p_2+p_3|\mathbf{1}]\bigr)\bigl(m[\mathbf{15}]-\langle\mathbf{1}|p_2+p_3|\mathbf{5}]\bigr)\\
 &=s_{54}\langle\mathbf{1}4\rangle\langle\mathbf{15}\rangle[\mathbf{15}],
\end{aligned}
\label{eq:p32-5-s54id}
\end{equation}
which holds for generic kinematics. In the remaining part, the relations of Eq.~\eqref{eq:p32-5-dcut13} give $[23]^2\langle\mathbf{1}2\rangle\langle\mathbf{1}3\rangle/s_{54}=[2\mathbf{1}][3\mathbf{1}]$. The value at $s_{13}=0$ is then $N_4$ on this double cut. Under the deformation, $N_4$ depends on $w$ only through $[\mathbf{1}4]$ and $s_{14}$, each linearly. It is therefore the linear function with both values, and it equals $P$ on the whole cut $s_{12}=0$. Dividing by $s_{12}s_{13}s_{14}$ gives $T_4$, whose denominator excludes all three protected channels. The lift is not unique, since any multiple of $s_{12}$ may be added to $N_4$. The lift written with $[2\mathbf{1}][3\mathbf{1}]$ also completes the $s_{13}$ and $s_{14}$ channels, as we check on both cuts. We also checked $\cut{s_{12}T_4}{s_{12}=0}=\cut{s_{12}(A_{12}-S_3)}{s_{12}=0}$ as an identity on a rational parametrization of the generic cut, with the mass and the polarizations kept symbolic.

The calculation was also checked against an independent ALT evaluation using the explicit four-state internal sum. For a channel polynomial $s_I(z)=d_{I2}z^2+d_{I1}z+d_{I0}$ and a rational summand reduced modulo this polynomial to $r_1z+r_0$, the sum over its two roots is $2r_0-r_1d_{I1}/d_{I2}$. Applying this operation to the channel contributions of the usual recursion provides a check independent of the chosen retained representatives. The recorded exact evaluations cover three kinematic points and the four transverse configurations $(\pm3/2,\pm3/2)$; two ALT choices were compared at the first point. These finite evaluations supplement the factorization and boundary argument and are not a substitute for an all-kinematics identity. The expressions also have the required photon little-group weights and degree three in each external massive spinor.

\bibliographystyle{JHEP}
\bibliography{ref}

\end{document}